\def\ARRCompactTables{1}
\providecommand{\ARRCompactTables}{1}
\documentclass[11pt]{article}

\usepackage[preprint]{acl}
\usepackage{times}
\usepackage{latexsym}
\usepackage{inconsolata}

\usepackage[utf8]{inputenc}
\usepackage[T1]{fontenc}
\usepackage{newunicodechar}
\newunicodechar{–}{\textendash}
\newunicodechar{’}{\textquoteright}
\newunicodechar{“}{\textquotedblleft}
\newunicodechar{”}{\textquotedblright}
\newunicodechar{′}{'}
\newunicodechar{ė}{\.{e}}
\newunicodechar{ū}{\={u}}
\newunicodechar{š}{\v{s}}
\usepackage{url}
\usepackage{booktabs}
\usepackage{amsfonts}
\usepackage{amssymb}
\usepackage{amsmath}
\usepackage{nicefrac}
\usepackage{microtype}
\usepackage{xcolor}
\definecolor{evidencebox}{RGB}{226,236,247}
\definecolor{figbeige}{RGB}{250,247,235}
\definecolor{caselabel}{RGB}{220,230,242}
\definecolor{figsteel}{RGB}{219,230,241}
\definecolor{figgold}{RGB}{245,194,51}
\definecolor{hdrtext}{HTML}{222A35}
\usepackage{graphicx}
\usepackage{multirow}
\usepackage{makecell}
\usepackage{threeparttable}
\usepackage{enumitem}
\usepackage[most]{tcolorbox}
\usepackage{listings}
\usepackage{subcaption}
\usepackage{bm}
\usepackage{tikz}
\usetikzlibrary{arrows.meta,calc,fit}
\usepackage{colortbl}
\usepackage{placeins}

\newcommand{\stitle}[1]{\vspace{1mm} \noindent {\bf #1}}

\graphicspath{{./}}


\title{Right Verdict, Right Evidence: Evidence-Contract Post-Training for Vulnerability Detection}

\author{%
  \bfseries\normalsize
  Yihao Hu\textsuperscript{1,*} \quad
  Xianglong Zeng\textsuperscript{2,*} \quad
  Pan Wang\textsuperscript{2,*} \quad
  Yitong Lin\textsuperscript{3} \\
  \bfseries\normalsize
  Hang Wang\textsuperscript{4} \quad
  Yiwen Zhao\textsuperscript{5} \quad
  Yuchen Mao\textsuperscript{6} \quad
  Li Hu\textsuperscript{2,\textdagger} \quad
  Zhihao Wen\textsuperscript{7,\textdagger} \\[0.3em]
  \normalfont\footnotesize
  \textsuperscript{1}Westlake University \quad
  \textsuperscript{2}University of Science and Technology of China \\
  \normalfont\footnotesize
  \textsuperscript{3}Zhejiang University \quad
  \textsuperscript{4}Sun Yat-sen University \quad
  \textsuperscript{5}Fudan University \\
  \normalfont\footnotesize
  \textsuperscript{6}Shanghai Jiao Tong University \quad
  \textsuperscript{7}Singapore Management University (SMU) \\[0.3em]
  \normalfont\footnotesize
  \textsuperscript{*}Equal contribution. \quad
  \textsuperscript{\textdagger}Corresponding authors.
}

\begin{document}
\raggedbottom
\maketitle
\begin{abstract}
LLM-based vulnerability detectors are often trained and judged on their verdicts, yet a correct verdict can have unsupported evidence. We call this \emph{verdict--evidence decoupling} and show that it is measurable: fine-tuning on labels alone raises accuracy while the supporting evidence gets worse. We present VulEvidence, which makes the evidence part of the target. A typed \emph{Evidence Contract}, comprising the verdict, execution trace, root cause or guard, security impact, and cited program entities, makes source-evidence claims explicit for auditing; \emph{evidence-contract post-training} learns contracts from four complementary views of vulnerable--patched pairs and aligns them with a reward that scores grounding as well as the verdict; and VulEvidence-Bench scores outputs against expert-audited references written in the same contract. On BenchVul, VulEvidence raises Qwen3-4B accuracy from 71.4\% to 83.5\% (85.0\% with Qwen3-8B), surpassing prompted frontier models in both accuracy and evidence quality as well as published task-specific detectors, and its findings in real codebases have earned 12 CVEs. One contract, shared by training, alignment, and evaluation, lets a detector's verdict and its evidence improve together.
\end{abstract}

\section{Introduction}\label{sec:intro}

Software vulnerabilities remain a persistent threat: the CVE Program published 28,961 records in 2023 and 40,077 in 2024~\cite{cveprogrammetrics}, and every alarm a detector raises must be triaged by hand. Large language models (LLMs) show promise in code generation, repair, and security analysis~\cite{agentcoder,CodeAgent,marscode,repairagent,pentestgpt,pentestagent}, yet most vulnerability detectors are still trained to map a function to a binary label~\cite{chen2023diversevul,fan2020ac}. Such supervision checks whether the verdict is right, not whether the model found the statements and program relations that justify it, which is exactly what an analyst needs to confirm an alarm.

\begin{figure*}[!t]
    \centering
    \includegraphics[width=0.88\textwidth]{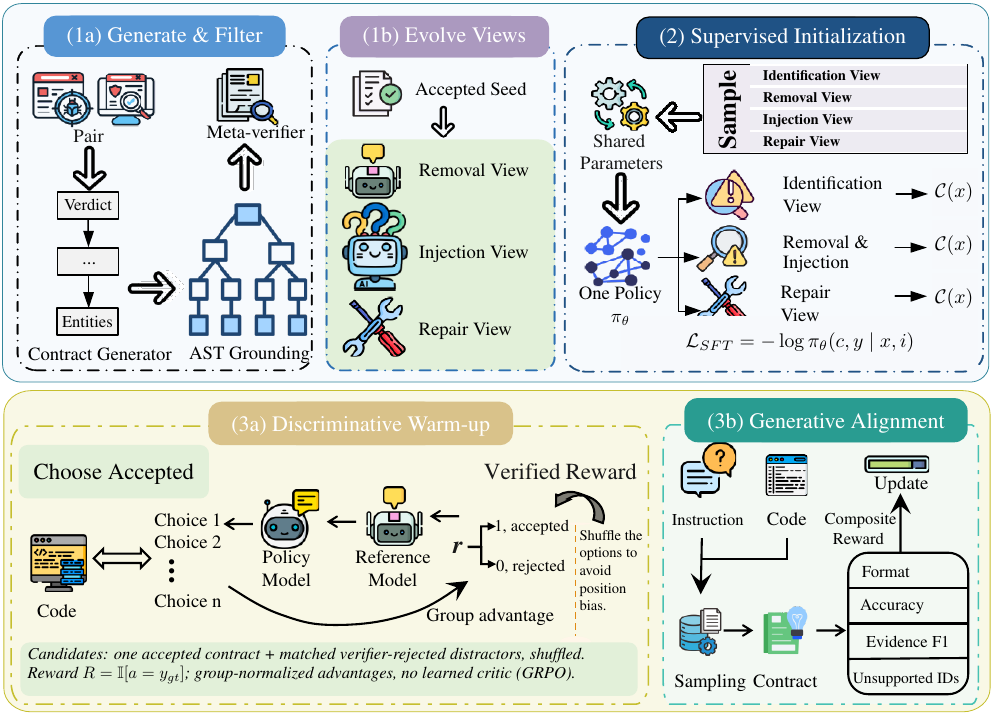}
    \vspace{-2mm}
    \caption{\textbf{The evidence is part of the target at every stage.} Label-only training scores the verdict alone; VulEvidence trains and aligns against a typed Evidence Contract. \emph{Top:} contracts built from vulnerable--patched pairs in four views (1a--1b) supervise one policy (2). \emph{Bottom:} GRPO rewards the evidence as well as the verdict (3a--3b). Result: a 4B model rises from 71.4\% to 83.5\% BenchVul accuracy and surpasses prompted frontier models in both accuracy and evidence quality.}
    \vspace{-2mm}
    \label{fig:main}
\end{figure*}

We call the resulting failure \emph{verdict--evidence decoupling}: because nothing in a label-only objective constrains the evidence, a detector can reach the right label from dataset artifacts or suspicious API names~\cite{chakraborty2021deep,Croft_2023,risse2025top}, and a fluent rationale can cite nonexistent entities, ignore a dominating guard, or assert a mechanism that is infeasible in the shown code~\cite{Ullah_2024,steenhoek2025errmachinevulnerabilitydetection}. The decoupling is measurable. Fine-tuning Qwen3-4B on labels alone raises verdict accuracy by 4.8 points while lowering evidence attribution by 6.1 and raising the hallucination rate by 8.8 (\autoref{tab:reasoning_results}), and prompted frontier models flag nearly every function as vulnerable, reaching about 99\% recall at 56--58\% precision (\autoref{tab:benchvul_results}), as when GPT-4-Turbo dismisses the guard of a patched path-traversal function (\S\ref{sec:case_study}). In security auditing this is costly, because a plausible explanation can encourage trust in correct verdicts with unsupported evidence, and prompting for chain-of-thought~\cite{wei2022chain} does not by itself make an explanation grounded~\cite{turpin2023language,lanham2023measuringfaithfulnesschainofthoughtreasoning}.

Existing remedies do not close this gap: saliency maps explain a verdict after the fact, and rationales distilled from stronger models or rewarded by preference can be persuasive without establishing semantic correctness~\cite{du2024generalization,wen2025boosting,weyssow2025r2vullearningreasonsoftware}. Removing the decoupling poses three challenges. \textbf{C1: Making evidence checkable.} A rationale helps only if its claims can be verified, yet free-form text leaves open which path, cause or guard, and program entities it asserts. \textbf{C2: Learning evidence, not just verdicts.} Labels carry no signal about evidence, vulnerable code alone admits token-level shortcuts, and outcome rewards can reinforce correct verdicts despite unsupported explanations~\cite{uesato2022solvingmathwordproblems}. \textbf{C3: Evaluating evidence credibly.} Endpoint benchmarks cannot see evidence, and a reasoning benchmark proposed and scored by LLMs risks generator-style bias, train--test contamination, and judge dependence.

VulEvidence meets all three challenges with one typed schema shared by training, alignment, and evaluation (\autoref{fig:main}). An Evidence Contract types every output as a verdict, an execution trace, a root cause or guard, a security impact, and the cited entities, each of which must resolve in the source (C1). A paired patch exposes a security-relevant edit, an operational contrast rather than formal causal identification. We therefore derive contracts from vulnerable--patched pairs in four views, identification, removal, injection, and repair, so that the model sees both sides of every fix (1a--1b); initialize one policy on them (2); and align it with GRPO in an easy-to-hard curriculum whose reward scores grounding as well as the verdict (3a--3b; C2). VulEvidence-Bench then scores outputs against expert-audited references written in the same contract (C3). Verdict correctness is therefore evaluated alongside evidence quality. The design tests one claim: \textbf{a single typed contract, shared by the training target, the alignment reward, and the benchmark reference, can improve a detector's verdict and evidence quality together.} Beyond accuracy, VulEvidence raises precision from about 57\% for prompted frontier models to 87\%, its gain over the backbone widens under repository, temporal, and CWE shifts, and every audited vulnerability class improves; matched controls compare typed and free-form supervision under controlled data and compute budgets. Our contributions are threefold:
\begin{itemize}[leftmargin=*,topsep=-1pt,itemsep=1.5pt,parsep=0pt,partopsep=0pt]
  \item We formulate \emph{verdict--evidence decoupling} and introduce the \emph{Evidence Contract}, a typed, source-checkable evidence target (C1, \S\ref{sec:contract}).
  \item We introduce \emph{evidence-contract post-training} and VulEvidence-Bench, which share one contract as training target, reward, and evaluation reference (C2, C3; \S\ref{sec:method}--\ref{sec:bench}).
  \item We show that a 4B model rises from 71.4\% to 83.5\% accuracy, beats prompted frontier models and published detectors, and found 12 CVE-assigned vulnerabilities (\S\ref{sec:experiments}).
\end{itemize}

\section{Related Work}\label{sec:related}
\stitle{Vulnerability detection.} Detectors encode tokens, graphs, or pretrained code representations to predict a label~\cite{li2018vuldeepecker,zhou2019devign,feng2020codebert,Fu_2022}, and recent LLM systems add retrieval, agents, synthetic reasoning, and on-policy alignment~\cite{du2025vulragenhancingllmbasedvulnerability,wang2025vulagent,wen2025boosting,li2025vulpo}. ReVD~\cite{wen2025boosting} combines bidirectional reasoning over vulnerable--fixed pairs, triplet SFT, and curriculum preference optimization; its VP-Score measures paired behavior. R2Vul~\cite{weyssow2025r2vullearningreasonsoftware} rewards well-founded explanations through AI-feedback preferences; VulEvidence instead types the evidence, checks it against the source, and shares its schema with the benchmark.

\stitle{Rationales and LLM judges.} Plausible rationales need not be faithful~\cite{jacovi2020faithfulness,turpin2023language}, so rationale benchmarks score evidence against human annotations~\cite{deyoung-etal-2020-eraser}, and LLM judges are biased~\cite{chen2024judgebias}, for instance toward a generator's style. We therefore separate generator, reference proposer, and judge by model family and validate against humans (\S\ref{sec:bench}); we know of no prior vulnerability benchmark with typed, field-audited, provenance-separated references. Finally, supervising intermediate steps rather than final answers yields more reliable reasoning~\cite{uesato2022solvingmathwordproblems,lightman2023letsverifystepstep}. Related agent work grounds supervision in observed decisions and verifier feedback~\cite{hu2026trajectory2gym,hu2026seal} and grounds task evaluation in inspected artifacts~\cite{lin2026verifybydoing}. The Evidence Contract carries these principles to vulnerability detection, with fields that can each be checked against the source (Appendix~\ref{app:related} extends this review).

\section{Evidence-Contract Post-Training}\label{sec:method}
A model developer holds, offline, vulnerable--patched pairs $(C_v,C_p)$ with oracle labels and privileged evidence $\mathcal K$ (root causes, sinks, and patch deltas); the deployed policy $\pi_\theta$ sees only a function $x$ and an instruction $i$.

\subsection{Evidence Contract}\label{sec:contract}
For a function that joins a user-supplied \texttt{name} onto a base directory and reads the result, a useful verdict names the path (\texttt{name} $\to$ \texttt{path.join(base,\,name)} $\to$ \texttt{readFile}), the cause (the joined path is never checked to stay under \texttt{base}), the impact (reads outside \texttt{base}), and the entities it relies on; without them, it cannot be audited. The Evidence Contract fixes this shape for every view:
\begin{equation}
\mathcal{C}(x)=\big(\hat{y},\,e_{trace},\,e_{root},\,e_{impact},\,V_e\big),
\end{equation}
where $\hat{y}$ is the verdict; $e_{trace}$, $e_{root}$, and $e_{impact}$ record the path, the root cause or guard, and the impact; and $V_e$ is the set of cited entities. Contract fields specify intended consistency, not a formal proof: the trace supports the root cause or guard, the impact follows from the trace, and every cited identifier resolves in the source. For non-vulnerable code, $e_{root}$ names the guard that blocks the candidate mechanism. \emph{Because every field is part of the target, a correct verdict alone neither minimizes the likelihood in Eq.~\ref{eq:sft} nor maximizes the reward in Eq.~\ref{eq:total_reward}; this is how the contract couples verdict and evidence.} The patch $\Delta(C_v,C_p)$ and the evidence explaining the oracle change form the pair's \emph{security-relevant intervention boundary}, which the views below read from both sides.

\subsection{Contract Construction}\label{sec:contract_construction}
Existing corpora provide $(x,y)$ pairs; training needs $(x,i,c,y)$ tuples with checked evidence. A Generate--Filter--Evolve pipeline builds them from vulnerable--patched pairs. \emph{Generate}: Gemini 2.5 Pro turns a code/label pair into a candidate contract. \emph{Filter}: the verdict must equal the oracle, every code-like token must resolve in the source AST, and a meta-verifier must score the trace above a threshold against $\mathcal K$, because an unsupported field in the target would teach the very decoupling we want to remove; this removes 38.6\% of candidates. \emph{Evolve}: each accepted identification seed is re-expressed in three further views that keep the oracle and the edited pair fixed. Filtering precedes evolution so that one unsupported seed cannot spawn several correlated targets. We sample 4,000 identification targets and evolve 6,000 complementary ones, 10,000 SFT examples in all (Appendix~\ref{app:data_filtering}); privileged evidence is used only offline, and no benchmark reference or judge output enters the pipeline.

\stitle{Bidirectional boundary views.} Identification alone weakly constrains learning, because a rule keyed to vulnerable tokens can satisfy it; the other views, like counterfactually augmented data~\cite{kaushik2020learningdifferencemakesdifference}, contrast minimally different programs and ask questions such a rule cannot answer. \emph{Removal}: given vulnerable code $C$ and the fix $\delta_{fix}$, explain which behavior changes and why the oracle becomes non-vulnerable. \emph{Injection}: given repaired code $F$ and an edit $\delta_{inj}$, explain how the defect returns. \emph{Repair}: given vulnerable code alone, propose a supported fix $F'$ without the gold patch. \autoref{tab:ablation_study} tests this mixture against equal-token single views and against free-form rationales.

\subsection{Supervised Contract Initialization}\label{sec:sft}
We initialize one policy on $\mathcal{D}_{mixed}$, the four views in a 4:2:2:2 ratio. Label-only fine-tuning and contract initialization use different targets:
\begin{equation}\label{eq:sft}
\begin{aligned}
\mathcal{L}_{label}&=-\mathbb{E}_{(x,i,y)}\log\pi_\theta(y\mid x,i),\\
\mathcal{L}_{SFT}&=-\mathbb{E}_{(x,i,c,y)\sim\mathcal{D}_{mixed}}\log\pi_\theta(c,y\mid x,i),
\end{aligned}
\end{equation}
where $x$, $i$, $c$, and $y$ denote code, instruction, contract, and verdict. The contract $c$ joins $y$ inside the likelihood, so the loss also depends on the generated evidence; everything else, including shared parameters and the absence of view-specific heads, is unchanged, which makes label-only fine-tuning a matched control (\autoref{tab:reasoning_results}).

\subsection{Curriculum Contract Alignment}\label{sec:curriculum}
Supervised initialization teaches the shape of a contract; alignment teaches the policy to prefer contracts whose evidence holds. We use GRPO~\cite{shao2024deepseekmath,Guo_2025}, a critic-free method that normalizes rewards within a group of sampled outputs (Appendix~\ref{app:grpo_background}), in an easy-to-hard curriculum~\cite{Bengio_2009} of two stages that separate judging evidence from writing it.

\stitle{Discriminative warm-up.} The policy picks the accepted trace among matched verifier-rejected distractors in a shared format, with reward $R_{warmup}(a)=\mathbb I[a=y_{gt}]$, so the only thing to learn is evidence compatibility.

\stitle{Generative alignment.} The policy then writes complete contracts under the composite reward
\begin{equation}
\label{eq:total_reward}
\begin{aligned}
R_{total}={}&
\underbrace{\lambda_{fmt}\mathbb{I}_{fmt}+\lambda_{acc}\mathbb{I}_{acc}}_{\text{Validity}}\\
&+\underbrace{\lambda_{evid}S_{evid}-\lambda_{lex}P_{lex}}_{\text{Grounding}},
\end{aligned}
\end{equation}
where $\mathbb{I}_{fmt}$ and $\mathbb{I}_{acc}$ reward format and verdict correctness, $S_{evid}$ is a softened identifier-overlap F1 against the accepted contract, and $P_{lex}$ counts generated identifiers absent from the source symbol table (Appendix~\ref{app:reward_details}). A correct verdict with invented evidence therefore earns little. The grounding terms are deliberately lexical and cheap to compute on every rollout; because a proxy reward can be over-optimized~\cite{pmlr-v202-gao23h}, we audit semantic validity, which they never score, separately, and it still improves (\S\ref{sec:reasoning_results}). Alignment adds about 20 GPU-hours to the 8 of SFT, and a compute-matched continued-SFT control (\autoref{tab:ablation_study}) checks that its gain is not just extra updates.

\section{VulEvidence-Bench and VulScore}\label{sec:bench}
VulEvidence-Bench complements endpoint-only datasets~\cite{ding2024vulnerability,zhou2019devign} by testing whether an explanation agrees with accepted vulnerability evidence, in the schema of \S\ref{sec:contract}.

\subsection{Benchmark Construction}
\begin{figure}[t]
\centering
\resizebox{0.88\columnwidth}{!}{%
\begin{tikzpicture}[x=1pt,y=1pt,
  font=\scriptsize,
  panel/.style={draw=black!75, dashed, rounded corners=7pt, line width=0.6pt},
  hdr/.style={rounded corners=3pt, fill=figbeige, draw=black!20, inner sep=2.5pt, font=\scriptsize\bfseries, text=hdrtext},
  bubble/.style={rounded corners=4pt, fill=black!8, inner sep=3.5pt, align=left, text width=#1, font=\fontsize{7}{8.2}\selectfont},
  lab/.style={align=center, inner sep=1pt, font=\fontsize{7}{8.2}\selectfont},
  arr/.style={-{Latex[length=1.5mm,width=1.4mm]}, line width=0.8pt, black!55},
  yarr/.style={-{Triangle[length=1.6mm,width=2.4mm]}, line width=2pt, figgold},
  ic/.style={inner sep=0pt},
]
\draw[panel] (0,0) rectangle (216,-52);
\node[hdr, anchor=north west] at (4,-3) {Step 1\quad Data refinement};
\node[ic] at (34,-24) {\includegraphics[height=14pt]{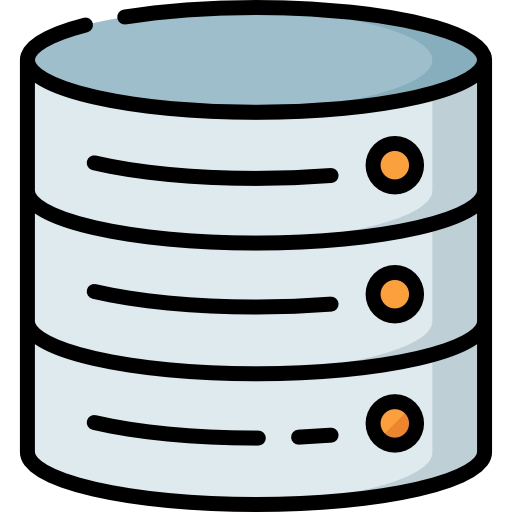}};
\node[lab, anchor=north] at (34,-33) {BenchVul\\functions};
\draw[arr] (52,-24) -- (84,-24);
\node[ic] at (106,-24) {\includegraphics[height=15pt]{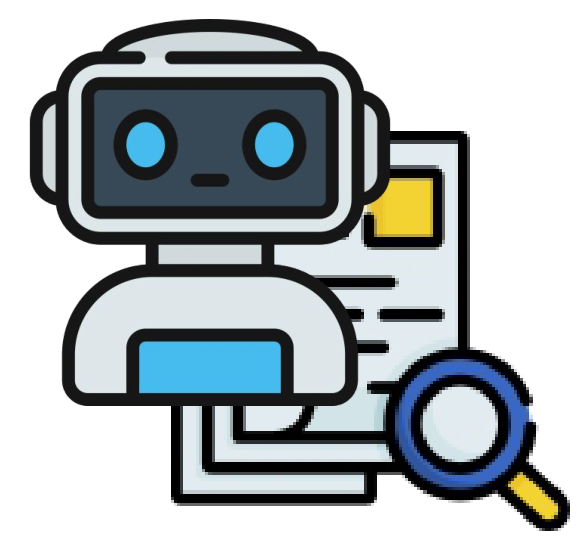}};
\node[lab, anchor=north] at (106,-33) {deduplicate \&\\normalize};
\draw[arr] (126,-24) -- (158,-24);
\node[ic] at (178,-24) {\includegraphics[height=14pt]{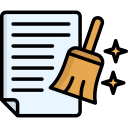}};
\node[lab, anchor=north] at (178,-33) {2,100 frozen functions\\with endpoint labels};
\draw[yarr] (108,-53) -- (108,-57);
\draw[panel] (0,-58) rectangle (216,-115);
\node[hdr, anchor=north west] at (4,-61) {Step 2\quad Reference proposal, Claude 3.7 Sonnet};
\node[bubble=92pt, anchor=north west] at (5,-73) {\textbf{Prompt:} Act as a security auditor. Analyze only the supplied function and its endpoint label; cite only visible code.};
\draw[yarr] (103,-92) -- (115,-92);
\node[bubble=86pt, anchor=north west] at (118,-73) {\textbf{Answer:}\\Execution trace: \dots\\Root cause or guard: \dots\\Security impact: \dots};
\draw[yarr] (108,-116) -- (108,-120);
\draw[panel] (0,-121) rectangle (216,-173);
\node[hdr, anchor=north west] at (4,-124) {Step 3\quad Human verification};
\node[ic] at (34,-145) {\includegraphics[height=14pt]{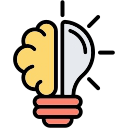}};
\node[lab, anchor=north] at (34,-154) {three researchers\\audit each field};
\draw[arr] (56,-145) -- (84,-145);
\node[ic] at (106,-145) {\includegraphics[height=14pt]{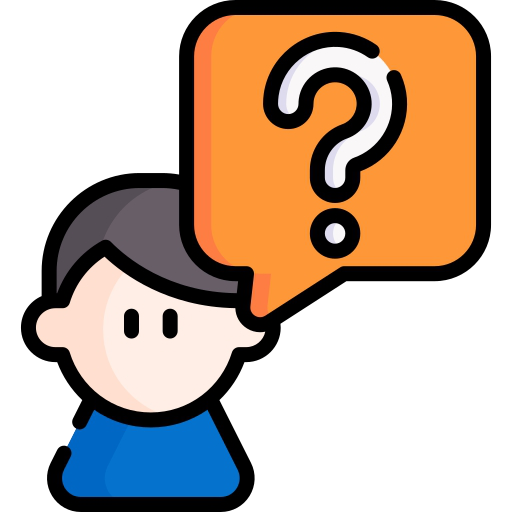}};
\node[lab, anchor=north] at (106,-154) {adjudicate frozen\\disagreements};
\draw[arr] (128,-145) -- (156,-145);
\node[ic] at (178,-145) {\includegraphics[height=14pt]{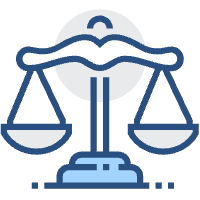}};
\node[lab, anchor=north] at (178,-154) {\textbf{VulEvidence-Bench}\\1,850 references};
\end{tikzpicture}%
}
\caption{\textbf{VulEvidence-Bench references are proposed by a third model family and audited by experts field by field.} Claude 3.7 Sonnet, distinct from the Gemini generator and the GPT-4.1 judge, proposes each reference from the frozen function and its label; three researchers audit every field, retaining 1,850 of 2,100 candidates.}\label{fig:benchmark}
\end{figure}

Claude 3.7 Sonnet proposes the three reference fields for each deduplicated BenchVul function (2024 MITRE Top 25 CWEs~\cite{li2025out,mitre_cwe_top25_2024}) from the frozen function and its label alone, without the patch, privileged evidence, or view instructions used in training (\autoref{fig:benchmark}). Three security researchers audit every field, reject 250 candidates (11.9\%), and adjudicate frozen disagreements, retaining 1,850 references; Krippendorff's $\alpha$~\cite{Krippendorff_2004} is .79--.86 per field and .84 for the overall decision (\autoref{tab:annotation_agreement}). Semantically equivalent evidence receives credit (protocol in Appendix~\ref{app:annotation_schema}).

\ifdefined\ARRCompactTables\else
\begin{table}[t]
\centering
\small
\setlength{\tabcolsep}{4pt}
\caption{Inter-rater agreement for benchmark auditing. Intervals are stratified bootstrap 95\% CIs.}\label{tab:annotation_agreement}
\begin{tabular}{lcc}
\toprule
\textbf{Audit decision} & $\alpha$ & \textbf{95\% CI} \\
\midrule
Execution trace & .82 & [.79, .85] \\
Root cause / guard & .86 & [.83, .89] \\
Security impact & .79 & [.75, .82] \\
Overall accept / reject & .84 & [.81, .87] \\
\bottomrule
\end{tabular}
\end{table}

\begin{table}[t]
\centering
\small
\setlength{\tabcolsep}{5pt}
\caption{Sensitivity to progressively stricter train--test decontamination. Clean training removes complete provenance groups before rationale generation.}\label{tab:clean_retraining}
\begin{tabular}{lrrr}
\toprule
\textbf{Protocol} & \textbf{Test $n$} & \textbf{Acc} & \textbf{VulScore} \\
\midrule
Original split & 2,100 & 83.5 & 67.6 \\
Clean test only & 2,092 & 83.3 & 67.4 \\
Clean training + clean test & 2,092 & 83.1 & 67.2 \\
\bottomrule
\end{tabular}
\end{table}
\fi

\begin{table}[t]
\centering
\caption{Robustness of the evaluation. Top: decontamination and clean retraining (Qwen3-4B). Bottom: independent references (Qwen3-8B; $\tau$ is model-ranking agreement; Appendix~\ref{app:reference_sensitivity}).}\label{tab:robustness}\label{tab:clean_retraining}
\scriptsize
\setlength{\tabcolsep}{3pt}
\renewcommand{\arraystretch}{0.9}
\begin{tabular*}{\columnwidth}{@{\extracolsep{\fill}}lrrr@{}}
\toprule
\textbf{Decontamination protocol} & $\boldsymbol{n}$ & \textbf{Acc} & \textbf{VulScore} \\
\midrule
Original split & 2,100 & 83.5 & 67.6 \\
Clean test & 2,092 & 83.3 & 67.4 \\
Clean train + clean test & 2,092 & 83.1 & 67.2 \\
\midrule
\textbf{Reference source} & $\boldsymbol{n}$ & \textbf{VulScore} & $\boldsymbol{\tau}$ \\
\midrule
Claude 3.7 + expert audit (primary) & 400 & 70.0 & 1.00 \\
Qwen3-Max + expert audit & 400 & 69.5 & .92 \\
Human consensus & 300 & 70.3 & .95 \\
\bottomrule
\end{tabular*}
\end{table}

\stitle{Measured overlap has a small effect on the scores.} Because contamination can inflate benchmark scores~\cite{sainz-etal-2023-nlp}, we audit it directly. Training rationales come from TitanVul, test functions from BenchVul, and no benchmark rationale or judge output enters SFT or RL (\autoref{tab:data_lineage}). Hash, provenance-group, MinHash, and AST audits flag only 8 test functions (0.38\%, \autoref{tab:decontamination}); as the top of \autoref{tab:robustness} shows, removing their provenance groups, and even retraining without them, moves accuracy/VulScore only from 83.5/67.6 to 83.1/67.2.

\ifdefined\ARRCompactTables\else
\begin{table*}[!t]
\centering
\small
\setlength{\tabcolsep}{5pt}
\caption{Data lineage and permitted use. ``Synthetic content'' identifies where an LLM contributes text; labels and code remain inherited from the upstream corpus.}
\label{tab:data_lineage}
\resizebox{\textwidth}{!}{%
\begin{tabular}{llll}
\toprule
\textbf{Artifact} & \textbf{Upstream source} & \textbf{Synthetic content} & \textbf{Use} \\
\midrule
Identification SFT & TitanVul training subset & Gemini 2.5 Pro candidate rationales & SFT \\
Evolved views & Accepted training seeds & Removal, injection, and repair rationales & SFT \\
RL curriculum & Accepted/rejected training candidates & Candidate trajectories & RL \\
BenchVul & Seven public sources & None for endpoint labels & Detection test \\
VulEvidence-Bench & Held-out BenchVul code & Claude 3.7 candidate references & Reasoning test \\
\bottomrule
\end{tabular}
}
\end{table*}
\fi

\ifdefined\ARRCompactTables\else
\begin{table}[!t]
\centering
\small
\setlength{\tabcolsep}{4pt}
\caption{Cross-corpus overlap audit between training data and the BenchVul test split. Candidate counts may overlap.}\label{tab:decontamination}
\begin{tabular}{lrr}
\toprule
\textbf{Audit} & \textbf{Flagged} & \textbf{Confirmed} \\
\midrule
Normalized exact hash & 0 & 0 \\
Repository/commit/CVE group & 6 & 6 \\
Token MinHash ($\geq .80$) & 14 & 3 \\
AST clone ($\geq .90$) & 21 & 5 \\
\bottomrule
\end{tabular}
\end{table}
\fi

\subsection{Metrics and VulScore}\label{sec:metrics}
We report three scores on $[0,100]$: verdict accuracy $\mathcal S_{acc}$; attribution $\mathcal S_{attr}$, the mean of entity coverage and semantic alignment with the accepted contract; and validity $\mathcal S_{valid}$, the mean of the inverted hallucination rate and verdict-conditioned reasoning consistency (Appendix~\ref{app:metric_details}). GPT-4.1 scores the last two under a human-written rubric, following LLM-as-a-judge practice~\cite{NEURIPS2023_91f18a12,liu-etal-2023-g,tong2024codejudge}, and VulScore combines all three,
\begin{equation}
\label{eq:vulscore}
    \text{VulScore} = \lambda_{1}\mathcal{S}_{acc} + \lambda_{2}\mathcal{S}_{attr} + \lambda_{3}\mathcal{S}_{valid},
\end{equation}
with weights $(.4,.3,.3)$; each component is also reported.

\ifdefined\ARRCompactTables\else
\begin{table*}[t]
\centering
\small
\setlength{\tabcolsep}{6pt}
\caption{Human validation and judge sensitivity on 300 outputs stratified by language, CWE, model, and verdict correctness.}\label{tab:judge_validation}
\begin{tabular}{llccc}
\toprule
\textbf{Dimension} & \textbf{Statistic} & \textbf{Human--human} & \textbf{GPT-4.1--human} & \textbf{Qwen3-Max--human} \\
\midrule
Attribution score & Spearman $\rho$ & .86 & .82 & .80 \\
Reasoning-validity score & Spearman $\rho$ & .84 & .79 & .78 \\
Hallucination decision & Cohen $\kappa$ & .80 & .74 & .72 \\
Model ranking & Kendall $\tau$ & .91 & .89 & .86 \\
\bottomrule
\end{tabular}
\end{table*}
\fi

\begin{table}[t]
\centering
\caption{Agreement with expert consensus on 300 stratified outputs: the GPT-4.1 judge nearly matches expert--expert agreement.}\label{tab:judge_validation}
\scriptsize
\setlength{\tabcolsep}{3pt}
\begin{tabular*}{\columnwidth}{@{\extracolsep{\fill}}lccc@{}}
\toprule
\textbf{Agreement} & \textbf{Expert--expert} & \textbf{GPT-4.1} & \textbf{Qwen3-Max} \\
\midrule
Attribution ($\rho$) & .86 & .82 & .80 \\
Validity ($\rho$) & .84 & .79 & .78 \\
Hallucination ($\kappa$) & .80 & .74 & .72 \\
Model ranking ($\tau$) & .91 & .89 & .86 \\
\bottomrule
\end{tabular*}
\end{table}

\stitle{Judge and reference validation.} On 300 outputs stratified by language, CWE, model, and verdict correctness, GPT-4.1 tracks expert consensus nearly as closely as experts track each other (\autoref{tab:judge_validation}). As the bottom of \autoref{tab:robustness} shows, alternative-reference evaluations retain the leading model ($\tau=.92$, $.95$). The model-assisted and human-reference rows use 400 and 300 items, respectively; their score difference does not isolate reference source.

\section{Evaluation}\label{sec:experiments}
Our central claim predicts better verdicts (\S\ref{sec:detection_results}), better rather than traded-away evidence (\S\ref{sec:reasoning_results}), and gains under matched supervision and compute controls (\S\ref{sec:component_analysis}).

\subsection{Experimental Setup}
BenchVul has 2,100 held-out functions (1,050 vulnerable--fixed pairs over the MITRE Top 25 CWEs~\cite{li2025out}; 460 C/C++, 378 Python, 262 Java, and a multilingual long tail), and VulEvidence-Bench has 1,850 accepted contracts. Beyond the function-disjoint default split, we test repository-grouped, temporal, and held-out-CWE partitions, file- and module-context pilots (300 and 180 focal functions with same-version callers, callees, and definitions), and the published TitanVul Real/Synth protocol.

All generative baselines use the same prompt, output limit, and parser. Within each split, controls use the same eligible code; single-view SFT matches tokens and continued SFT matches the main Qwen3-4B budget: 10k SFT, 1k Easy, 3k Hard examples, and 28 GPU-hours on four A100 80GB GPUs. The free-form controls distinguish SFT-only from identical subsequent GRPO. Trainable rows use three seeds; API and pretrained baselines are point estimates. Appendices~\ref{app:training_reproducibility} and~\ref{app:extended_detection} give protocols.

\ifdefined\ARRCompactTables
\begin{table*}[!t]
\centering
\caption{Detection performance on BenchVul. Overall covers all 2,100 functions; P/R are precision/recall of the vulnerable class (recall is not bolded: prompted models approach 100\% by flagging almost every function). Rows are ordered by Overall accuracy within each block. Uncertainty: Appendix~\ref{app:uncertainty}; published task-specific detectors: \autoref{tab:published_benchvul}.}\label{tab:benchvul_results}
\scriptsize
\setlength{\tabcolsep}{3.2pt}
\renewcommand{\arraystretch}{0.85}
\begin{tabular*}{\textwidth}{@{\extracolsep{\fill}}lcrrrrrrrrrr@{}}
\toprule
\multirow{2}{*}{\textbf{Model}} & \multirow{2}{*}{\textbf{Size}} & \multicolumn{2}{c}{\textbf{C/C++}} & \multicolumn{2}{c}{\textbf{Python}} & \multicolumn{2}{c}{\textbf{Java}} & \multicolumn{4}{c}{\textbf{Overall}} \\
\cmidrule(lr){3-4}\cmidrule(lr){5-6}\cmidrule(lr){7-8}\cmidrule(lr){9-12}
& & Acc & F1 & Acc & F1 & Acc & F1 & Acc & P & R & F1 \\
\midrule
\rowcolor{gray!12}\multicolumn{12}{@{}l}{\textit{Prompted / untuned baselines}} \\
Qwen3-Coder-30B & 30B & 55.4 & 68.8 & 52.9 & 67.4 & 55.0 & 68.5 & 54.3 & 52.3 & 97.6 & 68.1 \\
GPT-4.1 & API & 60.0 & 71.0 & 60.1 & 71.5 & 58.2 & 70.2 & 61.0 & 56.2 & 98.9 & 71.7 \\
GPT-4-Turbo & API & 63.0 & 73.0 & 59.8 & 71.3 & 61.1 & 71.8 & 62.7 & 57.4 & 99.1 & 72.7 \\
Gemini-2.5-Pro & API & 58.0 & 70.3 & 65.6 & 74.2 & 60.7 & 71.5 & 63.0 & 57.6 & 98.8 & 72.8 \\
Qwen3-4B (backbone) & 4B & 72.0 & 75.6 & 73.0 & 77.0 & 71.8 & 74.1 & 71.4 & 67.0 & 84.8 & 74.8 \\
Llama3.1-8B & 8B & 72.7 & 76.4 & 73.8 & 77.8 & 72.1 & 74.6 & 72.8 & 67.9 & 86.9 & 76.2 \\
Qwen3-Max & API & 80.0 & 81.4 & 70.4 & 76.9 & 76.0 & 78.4 & 73.9 & 67.5 & 91.9 & 77.9 \\
Qwen3-32B & 32B & 75.2 & 79.4 & 72.5 & 77.2 & 74.4 & 77.6 & 74.8 & 68.5 & 91.2 & 78.5 \\
Qwen3-8B (backbone) & 8B & 77.1 & 80.2 & 76.4 & 80.1 & 76.2 & 79.6 & 76.6 & 74.0 & 87.0 & 80.0 \\
\addlinespace[1pt]
\rowcolor{gray!12}\multicolumn{12}{@{}l}{\textit{Matched controls and full systems}} \\
Label-only FT & 4B & 74.8 & 76.3 & 76.5 & 78.4 & 75.9 & 75.9 & 75.7 & 74.0 & 79.2 & 76.5 \\
Identification-only & 4B & 77.7 & 78.1 & 79.2 & 80.1 & 78.0 & 77.6 & 78.3 & 77.6 & 80.2 & 78.9 \\
Compute-matched SFT & 4B & 79.3 & 79.4 & 80.9 & 81.5 & 80.5 & 80.2 & 80.6 & 80.4 & 81.2 & 80.8 \\
StarCoder2-7B full & 7B & 80.5 & 79.9 & 81.0 & 81.6 & 80.8 & 80.2 & 81.0 & 81.2 & 80.0 & 80.6 \\
\rowcolor{evidencebox}VulEvidence (Qwen3-4B) & 4B & 81.1 & 80.4 & 82.0 & 82.9 & 81.7 & 80.3 & 83.5 & 85.6 & 80.5 & 83.0 \\
\rowcolor{evidencebox}\textbf{VulEvidence (Qwen3-8B)} & 8B & \textbf{84.6} & \textbf{84.2} & \textbf{85.3} & \textbf{85.0} & \textbf{85.1} & \textbf{84.7} & \textbf{85.0} & \textbf{87.0} & 82.4 & \textbf{84.6} \\
\bottomrule
\end{tabular*}
\end{table*}

\begin{table*}[!t]
\centering
\caption{Reasoning quality on VulEvidence-Bench (GPT-4.1 judge). Cov/Sem form attribution and Hall/Cons validity; rows are ordered by VulScore within each block. Uncertainty: Appendix~\ref{app:uncertainty}.}\label{tab:reasoning_results}
\scriptsize
\setlength{\tabcolsep}{3.8pt}
\renewcommand{\arraystretch}{0.85}
\begin{tabular*}{\textwidth}{@{\extracolsep{\fill}}lcrrrrrrrr@{}}
\toprule
\multirow{2}{*}{\textbf{Model}} & \multirow{2}{*}{\textbf{Size}} & \multirow{2}{*}{$S_{acc}$} & \multicolumn{3}{c}{\textbf{Attribution}} & \multicolumn{3}{c}{\textbf{Validity}} & \multirow{2}{*}{\textbf{VulScore}} \\
\cmidrule(lr){4-6}\cmidrule(lr){7-9}
& & & Cov & Sem & $S_{attr}$ & Hall$\downarrow$ & Cons & $S_{valid}$ & \\
\midrule
\rowcolor{gray!12}\multicolumn{10}{@{}l}{\textit{Prompted / untuned baselines}} \\
Qwen3-Coder-30B & 30B & 56.5 & 27.1 & 27.0 & 27.1 & 72.9 & 37.7 & 32.4 & 40.5 \\
GPT-4.1 & API & 59.3 & 39.7 & 36.5 & 38.1 & 48.5 & 43.4 & 47.5 & 49.4 \\
GPT-4-Turbo & API & 61.1 & 40.4 & 37.4 & 39.0 & 47.1 & 43.8 & 48.3 & 50.6 \\
Gemini-2.5-Pro & API & 63.7 & 43.4 & 42.6 & 43.0 & 48.5 & 49.4 & 50.5 & 53.5 \\
Qwen3-4B (backbone) & 4B & 70.2 & 43.4 & 40.8 & 42.1 & 43.2 & 46.9 & 51.9 & 56.3 \\
Llama3.1-8B & 8B & 72.0 & 45.8 & 43.6 & 44.7 & 39.6 & 49.6 & 55.0 & 58.7 \\
Qwen3-Max & API & 72.1 & 48.2 & 46.8 & 47.5 & 40.4 & 54.9 & 57.2 & 60.3 \\
Qwen3-32B & 32B & 73.4 & 50.0 & 47.0 & 48.5 & 32.3 & 52.6 & 60.1 & 61.9 \\
Qwen3-8B (backbone) & 8B & 76.8 & 50.5 & 48.1 & 49.3 & 33.8 & 52.4 & 59.3 & 63.3 \\
\addlinespace[1pt]
\rowcolor{gray!12}\multicolumn{10}{@{}l}{\textit{Task-adapted controls and full systems}} \\
Label-only FT & 4B & 75.0 & 37.0 & 35.0 & 36.0 & 52.0 & 50.0 & 49.0 & 55.5 \\
Identification-only & 4B & 76.8 & 45.0 & 43.0 & 44.0 & 40.0 & 53.0 & 56.5 & 60.9 \\
Multi-view SFT only & 4B & 77.5 & 48.0 & 46.4 & 47.2 & 36.8 & 54.2 & 58.7 & 62.8 \\
Compute-matched SFT & 4B & 79.6 & 48.8 & 47.2 & 48.0 & 35.7 & 54.9 & 59.6 & 64.1 \\
StarCoder2-7B full & 7B & 82.0 & 50.5 & 48.1 & 49.3 & 31.5 & 53.5 & 61.0 & 65.9 \\
\rowcolor{evidencebox}VulEvidence (Qwen3-4B) & 4B & 84.3 & 52.0 & 49.1 & 50.6 & 30.1 & 54.6 & 62.2 & 67.6 \\
\rowcolor{evidencebox}\textbf{VulEvidence (Qwen3-8B)} & 8B & \textbf{85.5} & \textbf{54.2} & \textbf{51.8} & \textbf{53.0} & \textbf{26.0} & \textbf{58.6} & \textbf{66.3} & \textbf{70.0} \\
\bottomrule
\end{tabular*}
\end{table*}
\else
\begin{table*}[t]
    \centering
    \caption{Vulnerability detection results on BenchVul. Trainable entries are three-seed means; confidence intervals are in Appendix~\ref{app:uncertainty}.}\label{tab:benchvul_results}
    \setlength{\tabcolsep}{1mm}
    \resizebox{\textwidth}{!}{
        \begin{threeparttable}
        \begin{tabular}{l c cccc cccc cccc cccc}
            \toprule
            \multirow{2}{*}{\textbf{Models}} & \multirow{2}{*}{\textbf{Size}} &
            \multicolumn{4}{c}{\textbf{C/C++}} &
            \multicolumn{4}{c}{\textbf{Python}} &
            \multicolumn{4}{c}{\textbf{Java}} &
            \multicolumn{4}{c}{\textbf{All}} \\
            \cmidrule(lr){3-6}\cmidrule(lr){7-10}\cmidrule(lr){11-14}\cmidrule(lr){15-18}
            & & Acc & P & R & F1 & Acc & P & R & F1 & Acc & P & R & F1 & Acc & P & R & F1 \\
            \midrule
            \multicolumn{18}{l}{\textit{\textbf{Closed-source}}} \\
            GPT-4-Turbo~\cite{gpt-4-turbo} & API & 63.0 & 57.6 & 100.0 & 73.0 & 59.8 & 55.4 & 100.0 & 71.3 & 61.1 & 56.3 & 99.2 & 71.8 & 62.7 & 57.4 & 99.1 & 72.7 \\
            GPT-4.1~\cite{gpt-4.1} & API & 60.0 & 55.6 & 98.7 & 71.0 & 60.1 & 55.7 & 100.0 & 71.5 & 58.2 & 54.6 & 98.5 & 70.2 & 61.0 & 56.2 & 98.9 & 71.7 \\
            Gemini-2.5-Pro~\cite{google_gemini_25_pro} & API & 58.0 & 54.4 & 99.1 & 70.3 & 65.6 & 59.4 & 98.9 & 74.2 & 60.7 & 56.1 & 98.5 & 71.5 & 63.0 & 57.6 & 98.8 & 72.8 \\
            Qwen3-Max-Preview~\cite{qwen3max} & API & 80.0 & 76.1 & 87.4 & 81.4 & 70.4 & 63.1 & 98.4 & 76.9 & 76.0 & 71.3 & 87.0 & 78.4& 73.9 & 67.5 & 91.9 & 77.9 \\
            \midrule
            \multicolumn{18}{l}{\textit{\textbf{Open-source}}} \\
            GraphCodeBERT~\cite{guo2020graphcodebert} & 125M & 58.5 & 62.1 & 43.5 & 51.2 & 55.6 & 53.5 & 85.2 & 65.7 & 57.3 & 56.2 & 65.7 & 60.6 & 55.7 & 54.7 & 65.8 & 59.8 \\
            UniXcoder~\cite{guo2022unixcoder} & 126M & 71.3 & 81.0 & 55.7 & 66.0 & 81.5 & 77.9 & 87.8 & 82.6 & 74.0 & 82.5 & 61.0 & 70.2 & 75.8 & 79.8 & 69.1 & 74.0 \\
            Qwen3-4B~\cite{qwen3technicalreport} & 4B & 72.0 & 66.9 & 87.0 & 75.6 & 73.0 & 67.1 & 90.5 & 77.0 & 71.8 & 68.4 & 81.0 & 74.1 & 71.4 & 67.0 & 84.8 & 74.8 \\
            Qwen3-8B~\cite{qwen3technicalreport} & 8B & 77.1 & 74.5 & 86.9 & 80.2 & 76.4 & 73.6 & 87.9 & 80.1 & 76.2 & 74.0 & 86.1 & 79.6 & 76.6 & 74.0 & 87.0 & 80.0 \\
            Llama3.1-8B~\cite{llama3.1-8B} & 8B & 72.7 & 67.4 & 88.1 & 76.4 & 73.8 & 67.8 & 91.2 & 77.8 & 72.1 & 68.5 & 82.0 & 74.6 & 72.8 & 67.9 & 86.9 & 76.2 \\
            Qwen3-32B~\cite{qwen3technicalreport} & 32B & 75.2 & 68.0 & 95.2 & 79.4 & 72.5 & 66.0 & 93.1 & 77.2 & 74.4 & 69.1 & 88.6 & 77.6 & 74.8 & 68.5 & 91.2 & 78.5 \\
            Qwen3-Coder-30B~\cite{qwen3technicalreport} & 30B & 55.4 & 52.9 & 98.2 & 68.8 & 52.9 & 51.5 & 97.4 & 67.4 & 55.0 & 52.7 & 97.7 & 68.5 & 54.3 & 52.3 & 97.6 & 68.1 \\
            \midrule
            Label-only FT & 4B & 74.8 & 72.8 & 80.2 & 76.3 & 76.5 & 73.4 & 84.1 & 78.4 & 75.9 & 75.8 & 76.0 & 75.9 & 75.7 & 74.0 & 79.2 & 76.5 \\
            Identification-only SFT & 4B & 77.7 & 77.1 & 79.2 & 78.1 & 79.2 & 76.2 & 84.5 & 80.1 & 78.0 & 79.4 & 75.8 & 77.6 & 78.3 & 77.6 & 80.2 & 78.9 \\
            Compute-matched SFT & 4B & 79.3 & 80.8 & 78.0 & 79.4 & 80.9 & 78.5 & 84.7 & 81.5 & 80.5 & 82.2 & 78.3 & 80.2 & 80.6 & 80.4 & 81.2 & 80.8 \\
            StarCoder2-7B full~\cite{lozhkov2024starcoder2} & 7B & 80.5 & 82.0 & 78.0 & 79.9 & 81.0 & 78.5 & 85.0 & 81.6 & 80.8 & 83.5 & 77.1 & 80.2 & 81.0 & 81.2 & 80.0 & 80.6 \\
            \midrule
            VulEvidence (Qwen3-8B) & 8B & \textbf{84.6} & \textbf{86.0} & \textbf{82.5} & \textbf{84.2} & \textbf{85.3} & \textbf{87.2} & \textbf{82.9} & \textbf{85.0} & \textbf{85.1} & \textbf{86.8} & \textbf{82.7} & \textbf{84.7} & \textbf{85.0} & \textbf{87.0} & \textbf{82.4} & \textbf{84.6} \\
            VulEvidence (Qwen3-4B) & 4B & 81.1 & 83.6 & 77.4 & 80.4 & 82.0 & 79.0 & 87.3 & 82.9 & 81.7 & 86.7 & 74.8& 80.3 & 83.5 & 85.6 & 80.5 & 83.0 \\
            \bottomrule
        \end{tabular}
        \end{threeparttable}
    }

\end{table*}
\fi

\subsection{Detection Performance on BenchVul}\label{sec:detection_results}
\begin{table}[t]
\centering
\caption{VulEvidence leads in every column against the TitanVul-fine-tuned detectors published with BenchVul~\cite{li2025out} (Real/Synth protocol; mean(std) over three seeds).}\label{tab:published_benchvul}
\scriptsize
\setlength{\tabcolsep}{2.5pt}
\renewcommand{\arraystretch}{0.9}
\begin{tabular*}{\columnwidth}{@{\extracolsep{\fill}}lcrrrr@{}}
\toprule
\textbf{Model} & \textbf{Size} & \textbf{Real} & \textbf{Synth} & \textbf{Overall} & \textbf{F1} \\
\midrule
CodeBERT & 125M & 50.0(0.0) & 50.0(0.0) & 50.0 & 50.0 \\
GraphCodeBERT & 125M & 74.1(8.9) & 71.2(0.6) & 71.7 & 71.9 \\
UniXcoder & 126M & 84.9(2.1) & 74.9(0.3) & 76.7 & 77.1 \\
Llama-3.2-3B & 3B & 80.9(4.2) & 76.6(0.4) & 77.4 & 77.8 \\
Qwen2.5-Coder-1.5B & 1.5B & 88.1(2.6) & 78.5(0.7) & 80.2 & 80.6 \\
\midrule
\rowcolor{evidencebox}VulEvidence (Qwen3-4B) & 4B & \textbf{88.5} & \textbf{82.4} & \textbf{83.5} & \textbf{83.0} \\
\bottomrule
\end{tabular*}
\end{table}

\begin{table}[!t]
\centering
\caption{Recipe stages across scale and model family (BenchVul Acc/F1, VulScore).}\label{tab:cross_family_progression}
\scriptsize
\setlength{\tabcolsep}{3pt}
\renewcommand{\arraystretch}{0.9}
\begin{tabular*}{\columnwidth}{@{\extracolsep{\fill}}llrrr@{}}
\toprule
\textbf{Family} & \textbf{Stage} & \textbf{Acc} & \textbf{F1} & \textbf{VulScore} \\
\midrule
\multirow{3}{*}{Qwen3-4B} & Backbone & 71.4 & 74.8 & 56.3 \\
 & Multi-view SFT & 79.8 & 80.1 & 62.8 \\
 & Full curriculum & \textbf{83.5} & \textbf{83.0} & \textbf{67.6} \\
\midrule
\multirow{3}{*}{Qwen3-8B} & Backbone & 76.6 & 80.0 & 63.3 \\
 & Multi-view SFT & 82.1 & 82.0 & 66.0 \\
 & Full curriculum & \textbf{85.0} & \textbf{84.6} & \textbf{70.0} \\
\midrule
\multirow{3}{*}{StarCoder2-7B} & Backbone & 72.9 & 75.0 & 57.6 \\
 & Multi-view SFT & 78.8 & 79.1 & 63.4 \\
 & Full curriculum & \textbf{81.0} & \textbf{80.6} & \textbf{65.9} \\
\bottomrule
\end{tabular*}
\end{table}
\begin{table}[!t]
\centering
\caption{Qwen3-4B accuracy under distribution shift and added context; $\Delta=$ Full $-$ Base widens off the official split. Label/Id./MV: label-only, identification-only, multi-view SFT.}\label{tab:distribution_shift_results}
\scriptsize
\setlength{\tabcolsep}{1.5pt}
\renewcommand{\arraystretch}{0.9}
\begin{tabular*}{\columnwidth}{@{\extracolsep{\fill}}lrrrrrr@{}}
\toprule
\textbf{Protocol} & \textbf{Base} & \textbf{Label} & \textbf{Id.} & \textbf{MV} & \textbf{Full} & $\boldsymbol{\Delta}$ \\
\midrule
Official BenchVul & 71.4 & 75.7 & 78.3 & 79.8 & \textbf{83.5} & +12.1 \\
Repository-grouped & 65.8 & 69.3 & 72.4 & 74.1 & \textbf{78.6} & +12.8 \\
Temporal holdout & 64.7 & 68.5 & 71.1 & 73.2 & \textbf{77.5} & +12.8 \\
CWE-family holdout & 63.1 & 66.8 & 69.5 & 71.7 & \textbf{76.2} & +13.1 \\
\midrule
File context ($n$=300) & 61.8 & 65.5 & 68.7 & 71.4 & \textbf{76.0} & +14.2 \\
Module context ($n$=180) & 58.9 & 62.1 & 65.4 & 68.0 & \textbf{72.6} & +13.7 \\
\bottomrule
\end{tabular*}
\end{table}

\stitle{A 4B contract-trained model outperforms much larger prompted models.} As \autoref{tab:benchvul_results} shows, VulEvidence lifts Qwen3-4B accuracy/F1 from 71.4/74.8 to 83.5/83.0, a gain of 12.1 accuracy points (95\% CI [9.8,14.3], $p<.001$). The 4B model surpasses the 8$\times$ larger Qwen3-32B by 8.7 points and Qwen3-Max by 9.6, while code specialization alone does not help: Qwen3-Coder-30B ranks last (54.3\%). The gain holds in every language column (+9.0 to +9.9 points), and with the Qwen3-8B backbone VulEvidence reaches 85.0\%, the best result in each.

\stitle{VulEvidence also beats detectors fine-tuned for the task.} As \autoref{tab:published_benchvul} shows, VulEvidence beats every TitanVul-fine-tuned detector published with BenchVul, by the widest margin on the larger Synth partition (82.4\% vs.\ 78.5\%), and lifts overall accuracy from 80.2\% to 83.5\%. These detectors learn from the same TitanVul corpus as our contracts, and our label-only control on the same backbone reaches only 75.7\%: the comparison supports contract supervision under the evaluated protocol.

\stitle{Prompted models flag almost everything; VulEvidence discriminates.} The P and R columns of \autoref{tab:benchvul_results} reveal why: GPT-4-Turbo, GPT-4.1, and Gemini-2.5-Pro reach 98.8--99.1\% recall but only 56.2--57.6\% precision, labeling nearly every function vulnerable, patched or not, which props up their F1 while accuracy stays at 61--63\%; this echoes reports that LLMs rarely tell vulnerable from patched code~\cite{du2025vulragenhancingllmbasedvulnerability}. VulEvidence raises precision to 85.6\% (4B) and 87.0\% (8B), the highest of any system. False alarms are a leading reason developers abandon analysis tools~\cite{Johnson_2013,Sadowski_2018}; in short, VulEvidence learns when a guard makes code safe, the distinction the prompted models miss (\S\ref{sec:case_study}).

\stitle{Both stages help on every backbone.} \autoref{tab:cross_family_progression} traces the recipe stage by stage: it lifts Qwen3-8B from 76.6\% to 85.0\% and StarCoder2-7B from 72.9\% to 81.0\% accuracy, and on all three backbones contract SFT adds 5.5--8.4 accuracy points, curriculum alignment adds a further 2.2--3.7, and VulScore rises at each stage. Notably, the 4B VulEvidence model beats the untrained 8B backbone by 6.9 points: the recipe is worth more than doubling the model, and StarCoder2-7B trained with it (81.0\%) likewise beats every prompted model.

\stitle{The gain grows under distribution shift.} \autoref{tab:distribution_shift_results} stresses the model under distribution shift: across repository-grouped, temporal, and held-out-CWE splits, the gain over the backbone widens from 12.1 to 12.8--13.1 points ($\Delta$ column), because the shifts hurt the backbone more than VulEvidence. Even under the hardest shift, CWE-family holdout, VulEvidence (76.2\%) stays above the backbone's in-distribution accuracy (71.4\%). These stress tests support robustness, but do not identify the features causing a verdict. With same-version file or module context, the gain grows further, to 13.7--14.2 points.

\ifdefined\ARRCompactTables
\else
\begin{table*}[t]
    \centering
    \caption{Reasoning quality evaluation on VulEvidence-Bench. Trainable entries are three-seed means; confidence intervals are in Appendix~\ref{app:uncertainty}.}\label{tab:reasoning_results}
    \setlength{\tabcolsep}{3.0mm}
    \resizebox{\textwidth}{!}{%
    \begin{threeparttable}
    \begin{tabular}{l c c ccc ccc c}
        \toprule
        \multirow{2}{*}{\textbf{Models}} & \multirow{2}{*}{\textbf{Size}} & \multirow{2}{*}{$S_{acc}$} &
        \multicolumn{3}{c|}{\textbf{Attribution ($S_{attr}$)}} &
        \multicolumn{3}{c|}{\textbf{Validity ($S_{valid}$)}} &
        \multirow{2}{*}{\textbf{VulScore}} \\
        \cmidrule(lr){4-6}\cmidrule(lr){7-9}
        & & & Cov\tnote{1} & Sem & Avg & Hall$\downarrow$ & Cons & Avg & \\
        \midrule
        \multicolumn{10}{l}{\textit{\textbf{Closed-source LLMs}}} \\
        GPT-4-Turbo~\cite{gpt-4-turbo}& API & 61.1 & 40.4 & 37.4 & 39.0& 47.1 & 43.8 & 48.3 & 50.6 \\
        GPT-4.1~\cite{gpt-4.1} & API & 59.3 & 39.73 & 36.47 & 38.10 & 48.47 & 43.38 & 47.46 & 49.4 \\
        Gemini-2.5-Pro~\cite{google_gemini_25_pro} & API & 63.7 & 43.4&42.6 & 43.0 & 48.5 & 49.4 & 50.5 & 53.5 \\
        Qwen3-Max-Preview~\cite{qwen3max} & API & 72.1 & 48.2 & 46.8 & 47.5 & 40.4 & 54.9 & 57.2 & 60.3 \\
        \midrule
        \multicolumn{10}{l}{\textit{\textbf{Open-source LLMs}}} \\
        Qwen3-4B~\cite{qwen3technicalreport} & 4B & 70.2 & 43.4 & 40.8 & 42.1 & 43.2 & 46.9 & 51.9 & 56.3 \\
        Qwen3-8B~\cite{qwen3technicalreport} & 8B & 76.8 & 50.5 & 48.1 & 49.3 & 33.8 & 52.4 & 59.3 & 63.3 \\
        Llama3.1-8B~\cite{llama3.1-8B} & 8B & 72.0 & 45.8 & 43.6 & 44.7 & 39.6 & 49.6 & 55.0 & 58.7 \\
        Qwen3-32B~\cite{qwen3technicalreport} & 32B & 73.4 & 50.0 & 47.0 & 48.5 & 32.3 & 52.6 & 60.1 & 61.9 \\
        Qwen3-Coder-30B~\cite{qwen3technicalreport} & 30B & 56.5 & 27.1 & 27.0 & 27.1 & 72.9 & 37.7 & 32.4 & 40.5 \\
        \midrule
        Label-only FT & 4B & 75.0 & 37.0 & 35.0 & 36.0 & 52.0 & 50.0 & 49.0 & 55.5 \\
        Identification-only SFT & 4B & 76.8 & 45.0 & 43.0 & 44.0 & 40.0 & 53.0 & 56.5 & 60.9 \\
        Compute-matched SFT & 4B & 79.6 & 48.8 & 47.2 & 48.0 & 35.7 & 54.9 & 59.6 & 64.1 \\
        StarCoder2-7B full~\cite{lozhkov2024starcoder2} & 7B & 82.0 & 50.5 & 48.1 & 49.3 & 31.5 & 53.5 & 61.0 & 65.9 \\
        \midrule
        VulEvidence (Qwen3-8B) & 8B & \textbf{85.5} & \textbf{54.2} & \textbf{51.8} & \textbf{53.0} & \textbf{26.0} & \textbf{58.6} & \textbf{66.3} & \textbf{70.0} \\
        VulEvidence (Qwen3-4B) & 4B & 84.3 & 52.0 & 49.1 & 50.6 & 30.1 & 54.6 & 62.2 & 67.6 \\
        \bottomrule
    \end{tabular}
    \begin{tablenotes}
        \footnotesize
        \item[1] Cov: Coverage; Sem: Semantic consistency; Hall: Hallucination rate; Cons: Reasoning consistency.
    \end{tablenotes}
    \end{threeparttable}%
    }

\end{table*}
\fi

\subsection{Reasoning Evaluation on VulEvidence-Bench}\label{sec:reasoning_results}

\stitle{VulEvidence leads on every evidence metric.} As \autoref{tab:reasoning_results} shows, VulEvidence reaches 67.6 VulScore with Qwen3-4B and 70.0 with Qwen3-8B, above every prompted model, including Qwen3-Max (60.3) and the strongest, the Qwen3-8B backbone (63.3). Because the 4B model leads every baseline and control on all three VulScore components, its lead holds under any weighting. The 8B model also has the highest attribution (53.0) and the lowest hallucination rate (26.0\%), about half that of GPT-4.1 (48.5\%).

\stitle{Where labels trade evidence for accuracy, the contract improves both.} The label-only row of \autoref{tab:reasoning_results} exposes the decoupling: label-only fine-tuning raises $\mathcal S_{acc}$ from 70.2 to 75.0 while attribution falls from 42.1 to 36.0 and hallucination rises from 43.2 to 52.0, so its VulScore drops below the backbone (55.5 vs.\ 56.3). Every contract-supervised configuration instead raises both, up to 84.3 accuracy, 50.6 attribution, and 30.1 hallucination for the full recipe.

\stitle{Semantic errors fall by more than a third.} \autoref{tab:semantic_audit} looks behind valid identifiers: among outputs whose cited identifiers all occur in the source, semantic errors fall from 24\% for the backbone to 19\% after multi-view SFT and 15\% after the full curriculum, and every error type declines, with alignment lowering each one further beyond multi-view SFT, although the reward itself checks only lexical grounding. The largest reductions are in flow (8 $\to$ 5) and guard (7 $\to$ 4) errors, exactly the relations the contract names in $e_{trace}$ and $e_{root}$. The audit shows better output-level relations beyond the lexical reward, not internal causal faithfulness.

\begin{table}[!t]
\centering
\caption{Semantic errors behind valid cited identifiers (\% of 100 audited Qwen3-4B outputs per configuration).}\label{tab:semantic_audit}
\scriptsize
\setlength{\tabcolsep}{1.5pt}
\renewcommand{\arraystretch}{0.9}
\begin{tabular*}{\columnwidth}{@{\extracolsep{\fill}}lrrrrr@{}}
\toprule
\textbf{Configuration} & \textbf{Any} & \textbf{Flow} & \textbf{Def--use} & \textbf{Guard} & \textbf{Mechanism} \\
\midrule
Backbone & 24 & 8 & 5 & 7 & 4 \\
Multi-view SFT & 19 & 6 & 4 & 5 & 4 \\
VulEvidence & \textbf{15} & \textbf{5} & \textbf{3} & \textbf{4} & \textbf{3} \\
\bottomrule
\end{tabular*}
\end{table}

\begin{table}[t]
\centering
\caption{Per-CWE evidence audit (60 cases each): VulEvidence (Full) improves every class, most the two hardest for the backbone (Base).}\label{tab:cross_cwe_main}
\scriptsize
\setlength{\tabcolsep}{2.5pt}
\begin{tabular*}{\columnwidth}{@{\extracolsep{\fill}}llrrrrr@{}}
\toprule
& & \multicolumn{2}{c}{\textbf{Accuracy}} & \multicolumn{3}{c}{$\boldsymbol{\mathcal S_{valid}}$} \\
\cmidrule(lr){3-4}\cmidrule(l){5-7}
\textbf{CWE} & \textbf{Weakness} & Base & Full & Base & Full & $\Delta$ \\
\midrule
22 & Path traversal & 66.7 & 85.0 & 51.0 & 64.4 & +13.4 \\
79 & Cross-site scripting & 68.3 & 83.3 & 49.2 & 63.1 & +13.9 \\
89 & SQL injection & 70.0 & 86.7 & 52.0 & 66.2 & +14.2 \\
125 & Out-of-bounds read & 71.7 & 83.3 & 50.5 & 63.0 & +12.5 \\
190 & Integer overflow & 63.3 & 80.0 & 45.0 & 61.4 & \textbf{+16.4} \\
416 & Use after free & 60.0 & 76.7 & 42.5 & 58.9 & \textbf{+16.4} \\
\midrule
\multicolumn{2}{@{}l}{Macro (360 cases)} & 66.7 & 82.5 & 48.4 & 62.8 & +14.4 \\
\bottomrule
\end{tabular*}
\end{table}

\stitle{Every audited CWE improves.} \autoref{tab:cross_cwe_main} breaks the evidence audit down by CWE: over 360 cases, macro accuracy rises from 66.7\% to 82.5\% and $\mathcal S_{valid}$ from 48.4 to 62.8. Accuracy rises by 11.6--18.3 points on every class, and the largest validity gains (+16.4 each) come on the two classes hardest for the backbone, integer overflow and use-after-free.

\subsection{Component and Cost Analysis}\label{sec:component_analysis}
\stitle{Comparison with ReVD.} On the same backbone and split with approximately matched compute, gains are +2.6 accuracy points (95\% CI [0.7,4.5], $p\approx.008$) and +3.7 VulScore (CI [1.9,5.5], $p\approx7\times10^{-5}$). Both-correct Pair Accuracy rises from 56.4\% (backbone) to 66.8\% (ReVD) and 72.6\% (Full); this tests edit sensitivity, not causal faithfulness (Appendix~\ref{app:matched_protocol}).

\begin{table}[t]
\centering
\scriptsize
\setlength{\tabcolsep}{3pt}
\caption{Matched Qwen3-4B controls: detection accuracy, evidence quality, and both-correct pair accuracy.}\label{tab:matched_controls}
\begin{tabular*}{\columnwidth}{@{\extracolsep{\fill}}lrrr@{}}
\toprule
\textbf{Method} & \textbf{Acc} & \textbf{VulScore} & \textbf{Pair} \\
\midrule
ReVD (reproduced) & 80.9 & 63.9 & 66.8 \\
Free-form SFT + GRPO & 81.9 & 64.8 & --- \\
Hard-only RL, equal budget & 82.1 & 65.4 & --- \\
\textbf{VulEvidence} & \textbf{83.5} & \textbf{67.6} & \textbf{72.6} \\
\bottomrule
\end{tabular*}
\end{table}

\stitle{Typing and views provide different gains.} Multi-view SFT reaches 62.8 VulScore versus 61.8 for the best single view (repair); the +1.0 difference has paired-bootstrap 95\% CI [0.4,1.6]. Free-form SFT reaches 59.4 (\autoref{tab:ablation_study}); after identical GRPO it reaches 64.8 versus 67.6 with typed supervision (\autoref{tab:matched_controls}).

\stitle{Alignment improves on compute-matched SFT.} At 28 GPU-hours, VulScore rises from 64.1 to 67.6, about +3.5; accuracy improves by 2.9 points. The paired-example comparison gives 95\% CI [1.7,5.3] and $p<.001$; seed-level statistics are reported separately (Appendix~\ref{app:matched_sft_statistics}). No-Easy/No-Hard remove budget and cost 2.3/3.8 points; equal-budget Hard-only reaches 65.4. Appendix~\ref{app:sensitivity} reports curriculum-order controls.

\begin{table}[!t]
\centering
\caption{Component ablation on VulEvidence-Bench (Qwen3-4B); single-view rows are token-matched SFT.}\label{tab:ablation_study}
\scriptsize
\setlength{\tabcolsep}{2.2pt}
\renewcommand{\arraystretch}{0.9}
\begin{tabular*}{\columnwidth}{@{\extracolsep{\fill}}lrrrr@{}}
\toprule
\textbf{Variant} & $S_{acc}$ & $S_{attr}$ & $S_{valid}$ & \textbf{VulScore} \\
\midrule
Qwen3-4B backbone & 70.2 & 42.1 & 51.9 & 56.3 \\
\midrule
\rowcolor{evidencebox}\textbf{Full} & \textbf{84.3} & \textbf{50.6} & \textbf{62.2} & \textbf{67.6} \\
No Easy RL & 81.1 & 49.1 & 60.3 & 65.3 \\
Compute-matched SFT & 79.6 & 48.0 & 59.6 & 64.1 \\
No Hard RL & 79.4 & 47.3 & 59.4 & 63.8 \\
Multi-view SFT only & 77.5 & 47.2 & 58.7 & 62.8 \\
No multi-view SFT & 76.1 & 46.6 & 58.2 & 61.9 \\
Free-form multi-view SFT & 73.9 & 43.8 & 55.6 & 59.4 \\
\midrule
Repair-only SFT & 77.2 & 45.8 & 57.1 & 61.8 \\
Removal-only SFT & 77.0 & 45.5 & 57.0 & 61.6 \\
Identification-only SFT & 76.8 & 44.0 & 56.5 & 60.9 \\
Injection-only SFT & 75.8 & 44.7 & 56.5 & 60.7 \\
\bottomrule
\end{tabular*}
\end{table}

\subsection{Case Study}\label{sec:case_study}
\begin{figure}[t]
\centering
\includegraphics[width=0.7\columnwidth]{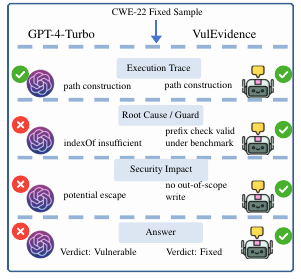}
\vspace{-2mm}
\caption{\textbf{Contract fields expose different guard interpretations.} Benchmark-label agreement alone does not validate the claimed guard.}\label{fig:case_cwe22}
\end{figure}

\stitle{Contract fields expose a disagreement about the guard.} \autoref{fig:case_cwe22} compares a JavaScript CWE-22 extractor labeled \emph{fixed}. Both models trace the same path. GPT-4-Turbo questions the \texttt{indexOf} prefix check and predicts vulnerable; VulEvidence treats it as protective and matches the benchmark label. The guard field localizes the disagreement for an analyst. Label agreement alone does not establish directory containment without the surrounding code and assumptions.

\subsection{Deployment}\label{sec:deployment}
\stitle{VulEvidence finds real, high-severity vulnerabilities.} As an auditing assistant on open-source and enterprise software, VulEvidence surfaced 18 researcher-validated vulnerabilities, 13 of them rated Critical (4) or High (9) in our CVSS assessment. Through coordinated disclosure, 16 (89\%) have been acknowledged by maintainers, 14 fixed, and 12 assigned CVEs, spanning cross-site scripting, SQL injection, and unrestricted file upload; \autoref{tab:discovered_cves}(b) in Appendix~\ref{app:qualitative_deployment} lists them. These live codebases lie outside any benchmark, suggesting that the gains carry over to practical auditing.

\section{Conclusion}\label{sec:conclusion}
Label-only supervision lets a detector's verdict and evidence decouple; VulEvidence re-couples them with one typed Evidence Contract that serves as the supervised target, the structure of the alignment reward, and the reference format of an expert-audited benchmark. A 4B model trained this way rises from 71.4\% to 83.5\% accuracy on BenchVul, surpasses prompted frontier models in both accuracy and evidence quality, and has earned 12 CVEs. More broadly, sharing one contract across training, alignment, and evaluation is a recipe we expect to transfer to static-analysis triage, code review, and patch validation.
\FloatBarrier
\section*{Limitations}\label{sec:limitations}
Evidence is checked lexically and scored by a judge, not verified. The grounding reward only tests that cited identifiers resolve in the source, and attribution and validity are scored by GPT-4.1 against LLM-proposed, expert-audited references; training contracts are LLM-generated and filtered rather than verified. This is a deliberate trade-off that keeps contracts cheap to build and to reward at scale, and the human, alternative-judge, and alternative-reference checks in \S\ref{sec:metrics} show that rankings are preserved across judges and references. Some outputs whose identifiers all resolve can still assert an infeasible path, a wrong def--use link, or an ignored guard (\autoref{tab:semantic_audit}). The natural next step is to make the contract checkable by program analysis: a trace is a claim about reachability and data flow that lightweight intra-procedural analysis can confirm or refute, as LLM-assisted static analyzers already do for candidate sinks~\cite{li2025iris}, which would turn the lexical grounding term into a semantic one and give the benchmark a verifier that needs no judge.

The contract is also function-level. Training and the core evaluation operate on a single function from the MITRE Top 25 CWEs; the file- and module-context pilots help but do not establish repository-level localization. Function-level contracts were chosen because every cited entity must resolve in the supplied source, which is what makes a contract auditable. Extending the schema with retrieved callers, callees, and definitions, so that cited entities may lie outside the focal function while remaining resolvable, as repository-level LLM auditors do~\cite{guo2025repoaudit}, is the direct path to repository-scale evidence contracts; until then, the operating mode we recommend is the one used in our deployment triage, where researchers manually validate every candidate. The reference schema permits \texttt{insufficient\_\allowbreak evidence} (Appendix~\ref{app:annotation_schema}), but the detector has no calibrated abstention mechanism.

\section*{Ethical Considerations}
Automated vulnerability analysis is dual-use. VulEvidence is used to prioritize candidate findings, not to autonomously exploit systems or publish unverified claims. Researchers manually validate candidates, notify affected maintainers, follow coordinated-disclosure timelines, and withhold exploit-enabling details until remediation. Synthetic rationale generation can also reproduce model or dataset biases; release artifacts should document provenance, filtering decisions, licenses, and known failure modes.

\bibliography{references}

\appendix
\raggedbottom
\captionsetup[table]{font=small,labelfont=bf,justification=raggedright,singlelinecheck=false,skip=6pt}
\setlength{\textfloatsep}{12pt plus 2pt minus 2pt}
\setlength{\floatsep}{10pt plus 2pt minus 2pt}
\setlength{\dbltextfloatsep}{12pt plus 2pt minus 2pt}
\setlength{\dblfloatsep}{10pt plus 2pt minus 2pt}
\newcommand{\apptablestyle}{%
  \footnotesize
  \setlength{\tabcolsep}{4pt}%
  \renewcommand{\arraystretch}{1.14}%
}

\FloatBarrier
\suppressfloats[t]
\section{Benchmark Construction and Validation}\label{app:benchmark_validation}
\subsection{Structured Reference Schema}\label{app:annotation_schema}
Each VulEvidence-Bench item contains the function, its endpoint label, and one accepted three-field reference. \autoref{tab:annotation_schema} makes the annotation contract explicit; it describes the required output rather than silently treating free-form chain-of-thought as ground truth.

\begin{table}[ht]
\centering
\apptablestyle
\caption{\textbf{Reference schema.} Required fields and audit questions for a candidate VulEvidence-Bench reference.}\label{tab:annotation_schema}
\begin{tabular}{@{}>{\raggedright\arraybackslash}p{0.25\columnwidth}>{\raggedright\arraybackslash}p{0.69\columnwidth}@{}}
\toprule
\textbf{Field} & \textbf{Required content and audit question} \\
\midrule
Execution Trace & Ordered statements, predicates, and data flow relevant to the defect or guard. Is the path feasible in the shown function? \\
Root Cause or Guard & The operation that creates the weakness, or the check that blocks it. Are all cited entities present and is the relation necessary? \\
Security Impact & The consequence supported by the trace and root cause/guard. Does it follow without introducing unstated program behavior? \\
\bottomrule
\end{tabular}
\end{table}

Reference annotation takes the language, frozen function, and accepted endpoint label as input and returns \texttt{execution\_trace}, \texttt{root\_cause\_or\_guard}, and \texttt{security\_impact}. Fields cite visible entities; \texttt{insufficient\_evidence} identifies a field unsupported by the available function. Unlike training-contract generation, this workflow excludes the patch, privileged security evidence, and view-evolution instructions. The interface described here is not a verbatim prompt.

For a reproducible release, each annotation batch must also record the annotator provider and exact model snapshot, full system and user prompts, decoding parameters, candidate output, rejection reason, individual expert decisions, and adjudicated result. These provenance fields are distinct from the three-field rationale shown to an evaluated model. They are necessary to test whether the benchmark annotator shares a model family or style with the training generator.

\subsection{Data Lineage and Decontamination}\label{app:audit_validation}
\emph{Synthetic} denotes LLM-contributed text only; endpoint labels and code remain inherited from the upstream corpora. Training rationales originate from TitanVul examples, whereas held-out BenchVul code and labels receive separately audited references for VulEvidence-Bench. The constructed pool contains 10,000 SFT examples and 5,000 RL trajectories; the main run uses 1,000 Easy and 3,000 Hard examples from that pool. Detection covers 2,100 functions, of which 1,850 have accepted evidence references; these are overlapping evaluation cohorts, not 3,950 distinct functions.

\begin{table*}[!t]
\centering
\apptablestyle
\caption{\textbf{Data provenance and overlap audit.} Corpus composition and cross-corpus checks; decontamination sensitivity is reported in \autoref{tab:robustness}.}
\label{tab:audit_dashboard}\label{tab:data_lineage}\label{tab:data_mixture}\label{tab:decontamination}
\begin{tabular*}{\textwidth}{@{\extracolsep{\fill}}>{\raggedright\arraybackslash}p{.23\textwidth}>{\raggedright\arraybackslash}p{.22\textwidth}>{\raggedright\arraybackslash}p{.36\textwidth}r@{}}
\toprule
\rowcolor{evidencebox}\multicolumn{4}{@{}l}{\textbf{(a) Artifact boundary and permitted use}}\\
\midrule
\textbf{Artifact} & \textbf{Source} & \textbf{LLM contribution / use} & \textbf{$n$} \\
\midrule
Identification SFT & TitanVul train & Gemini candidates; SFT & 4,000 \\
Evolved views & Accepted seeds & Removal, injection, repair; SFT & 6,000 \\
RL curriculum & Training candidates & Constructed trajectory pool & 5,000 \\
BenchVul & Seven public corpora & No synthetic endpoint labels; test & 2,100 \\
VulEvidence-Bench & Held-out BenchVul & Claude candidates + expert audit; test & 1,850 \\
\textbf{Entries (overlapping)} & & & \textbf{18,950} \\
\bottomrule
\end{tabular*}
\par\medskip
\begin{tabular*}{\textwidth}{@{\extracolsep{\fill}}lrr@{}}
\toprule
\rowcolor{evidencebox}\multicolumn{3}{@{}l}{\textbf{(b) Cross-corpus overlap audit}}\\
\midrule
\textbf{Audit} & \textbf{Flagged} & \textbf{Confirmed} \\
\midrule
Exact normalized hash & 0 & 0 \\
Repository/commit/CVE & 6 & 6 \\
Token MinHash ($\geq .80$) & 14 & 3 \\
AST clone ($\geq .90$) & 21 & 5 \\
\bottomrule
\end{tabular*}
\end{table*}

Eight unique test functions (0.38\%) match at least one audit threshold. Removing their complete provenance groups before rationale generation and retraining changes accuracy/VulScore from 83.5/67.6 to 83.1/67.2. This rules out the measured overlaps as the primary explanation, but not semantic relatives below the thresholds or exposure in opaque pretraining corpora.

\subsection{Human, Reference, and Judge Validation}\label{app:reference_sensitivity}
Three researchers audit benchmark-reference candidates; two additional security raters score the stratified judge-validation subset. We also rescore the same saved model outputs against independently accepted reference sources so that reference style and judge identity are tested separately.

\begin{table*}[!t]
\centering
\apptablestyle
\caption{\textbf{Reference agreement and sensitivity.} Judge--expert agreement appears in \autoref{tab:judge_validation}; rank $\tau$ is measured against the primary model ordering.}
\label{tab:annotation_agreement}\label{tab:reference_source}
\begin{tabular*}{\textwidth}{@{\extracolsep{\fill}}lcc@{}}
\toprule
\rowcolor{evidencebox}\multicolumn{3}{@{}l}{\textbf{(a) Expert reference agreement}}\\
\midrule
\textbf{Audit decision} & $\boldsymbol{\alpha}$ & \textbf{95\% CI} \\
\midrule
Execution trace & .82 & [.79, .85] \\
Root cause / guard & .86 & [.83, .89] \\
Security impact & .79 & [.75, .82] \\
Overall accept / reject & .84 & [.81, .87] \\
\bottomrule
\end{tabular*}
\par\medskip
\begin{tabular*}{\textwidth}{@{\extracolsep{\fill}}lrrrrr@{}}
\toprule
\rowcolor{evidencebox}\multicolumn{6}{@{}l}{\textbf{(b) Accepted-reference sensitivity}}\\
\midrule
\textbf{Reference source} & \textbf{$n$} & $S_{attr}$ & $S_{valid}$ & \textbf{VulScore} & $\boldsymbol{\tau}$ \\
\midrule
Claude 3.7 + expert audit & 400 & 53.0 & 66.3 & 70.0 & 1.00 \\
Qwen3-Max + expert audit & 400 & 52.0 & 65.7 & 69.5 & .92 \\
Human consensus & 300 & \textbf{53.5} & \textbf{66.9} & \textbf{70.3} & \textbf{.95} \\
\bottomrule
\end{tabular*}
\par\smallskip
\begin{minipage}{\textwidth}\footnotesize
All three reference sources preserve the leading configuration. Agreement remains high enough for aggregate comparison but is not perfect; accordingly, VulScore is reported as judge-conditioned and never replaces its component metrics.
\end{minipage}
\end{table*}

\subsubsection{Judge Disagreement Audit}\label{app:judge_failures}
Two security raters independently inspect every judge--human disagreement and adjudicate the underlying failure mode. Counts are not mutually overlapping before adjudication; the table assigns each output to its primary cause.
\begin{table}[!htbp]
\centering
\apptablestyle
\setlength{\tabcolsep}{3pt}
\caption{\textbf{Judge disagreement audit.} Adjudicated failures on the 300-output human-validation subset.}\label{tab:judge_failure_audit}
\begin{tabular*}{\columnwidth}{@{\extracolsep{\fill}}lrr@{}}
\toprule
\textbf{Primary failure mode} & \textbf{GPT-4.1} & \textbf{Qwen3-Max} \\
\midrule
Infeasible flow / def--use & 11 & 13 \\
Equivalent evidence under-scored & 9 & 10 \\
Correct verdict, wrong mechanism & 8 & 8 \\
Missing-context assumption & 6 & 7 \\
Other rubric boundary & 4 & 5 \\
\midrule
\textbf{Total disagreements} & \textbf{38} & \textbf{43} \\
\bottomrule
\end{tabular*}
\end{table}

Representative failures include accepting a claimed sink path after an unconditional return and under-scoring an equivalent dominating-guard explanation expressed through an alias. The totals correspond to 12.7\% and 14.3\% of the audited subset for GPT-4.1 and Qwen3-Max, respectively.

\subsection{Evaluation Metric Definitions}\label{app:metric_details}
For dataset $\mathcal D$, verdict accuracy is
\begin{equation}
\mathcal S_{acc}=\frac{100}{|\mathcal D|}\sum_i\mathbb I(\hat y_i=y_i).
\end{equation}
Entity coverage $\mathcal M_{cov}$ measures whether the output cites reference-relevant functions, variables, and operations; semantic alignment $\mathcal M_{sem}$ scores agreement with the accepted execution path, cause or guard, and impact. Attribution is
\begin{equation}
\mathcal S_{attr}=\tfrac12(\mathcal M_{cov}+\mathcal M_{sem}).
\end{equation}
The judge also reports unsupported entities, paths, dependencies, or mechanisms as hallucination rate $\mathcal M_{hal}$ and scores whether the rationale supports its own verdict as consistency $\mathcal M_{cons}$. On the $[0,100]$ scale,
\begin{equation}
\mathcal S_{valid}=\tfrac12[(100-\mathcal M_{hal})+\mathcal M_{cons}].
\end{equation}
These are external agreement measures and do not reveal the model's internal computation.
Appendix~\ref{app:evaluation_protocol} specifies the detector--judge boundary, field processing, and common evaluation denominators.

\FloatBarrier
\suppressfloats[t]
\section{Training and Reproducibility}\label{app:training_reproducibility}

\subsection{Generation and Verification Interfaces}\label{app:stage_interfaces}
\stitle{Evidence Contract Generation.} Gemini 2.5 Pro receives the programming language, source code, endpoint label, available vulnerability metadata, and patch information during offline construction. It returns a candidate verdict, execution trace, root cause or protective guard, security impact, and cited program entities. The accepted identification seeds are transformed into removal, injection, and repair views while preserving the endpoint oracle; training uses a 4:2:2:2 mixture. Benchmark references are constructed separately by Claude and independently expert-reviewed (Appendix~\ref{app:annotation_schema}).

\stitle{Meta-verifier.} The verifier receives a candidate contract, source code, patch difference, and privileged evidence $\mathcal K$.\par\smallskip
\noindent\textbf{Correctness} assesses whether the verdict and claimed vulnerability mechanism or guard agree with the oracle and security evidence.\par\smallskip
\noindent\textbf{Alignment} assesses whether the trace, cause/guard, impact, and cited entities agree with each other and the security-relevant edit.\par\smallskip
\noindent\textbf{Fidelity} assesses whether these claims stay within the available code and evidence, without invented entities, infeasible dependencies, or unsupported context. Fidelity denotes output-level support, not internal computational faithfulness.

The verifier returns these assessments, their supporting evidence, a scalar selection score $S$, and an acceptance decision. Dimension-level diagnostics, oracle agreement, and source-identifier checks are distinct from the scalar threshold.

\subsection{Data Filtering and Reward Definitions}\label{app:data_filtering}
For generated trace/verdict pairs $(r_i,y_i)$ with oracle $y^*$, verdict filtering gives
\begin{equation}
\mathcal D_{valid}=\{(r_i,y_i)\mid y_i=y^*\}.
\end{equation}
Let $\mathcal V_{src}$ be source identifiers and $\mathcal T(r)$ the code-like tokens in a trace. AST grounding uses
\begin{equation}
S_{fact}(r,x)=
\frac{|\{t\in\mathcal T(r)\mid t\in\mathcal V_{src}\}|}
{|\mathcal T(r)|+\epsilon},
\end{equation}
after which the meta-verifier retains
\begin{equation}
\mathcal D_{final}=\{(r_i,y_i)\mid S(r_i\mid\mathcal K)>\tau\}.
\end{equation}
The meta-verifier threshold is $\tau=0.80$, with strict acceptance $S>\tau$; equality does not pass. Label consistency, source-identifier grounding, and verifier quality are separate gates: passing a later score does not override a failed oracle or identifier check. A filtering record distinguishes the raw dimensional assessments, score, accept/reject decision, and reason for rejection. Filtering occurs before view evolution. These checks reduce unsupported targets but do not formally verify program semantics. Privileged evidence $\mathcal K$ is available only during offline construction; this quality threshold is separate from the decontamination similarity threshold.

\subsubsection{Grounding Reward}\label{app:reward_details}
For predicted identifiers $\mathcal V_{pred}$,
\begin{equation}
P_{lex}=|\{v\in\mathcal V_{pred}\mid v\notin\mathcal V_{src}\}|.
\end{equation}
Let $T_{pred}$ and $T_{gt}$ be predicted and reference identifier sets. With standard recall $R$ and relaxation coefficient $\alpha=.5$,
\begin{equation}
\begin{aligned}
S_{evid}&=\frac{2P_{soft}R}{P_{soft}+R+\epsilon},\\
P_{soft}&=\min\left(1,\frac{|T_{pred}\cap T_{gt}|}
{\alpha|T_{pred}|+\epsilon}\right).
\end{aligned}
\end{equation}
$P_{lex}$ detects unresolved names but not incorrect relations among valid identifiers; the semantic audit is therefore reported separately.

\subsection{Training Protocol and Objective}
Each training run uses 4 $\times$ NVIDIA A100 (80GB) GPUs with the verl~\cite{Sheng_2025} and LlamaFactory~\cite{zheng-etal-2024-llamafactory} frameworks. Trainable configurations use three random seeds and tables report arithmetic means where applicable. Seed-level dispersion and paired test-set uncertainty are distinguished below. Framework names and model families identify the implementation; they do not specify exact software revisions or checkpoint snapshots.

All trainable comparisons use the same provenance-level train, validation, and test partitions established before rationale generation. The prompt schema, evaluation parser, decoding protocol, and pool of eligible training functions are held fixed across the label-only, identification-only, multi-view, and curriculum configurations. Thus, named controls differ only in their supervision target, included views, or allocated optimization budget.

Each seed starts from the same public base checkpoint with an independently initialized adapter and shuffled training order. Checkpoint selection follows one validation rule fixed for all configurations; BenchVul and VulEvidence-Bench are used only after selection. We retain per-example predictions and generated contracts for paired bootstrap tests, judge swaps, and manual failure audits rather than recomputing only aggregate scores.

During supervised contract initialization, we fine-tune the Qwen3-4B base model. Unlike standard instruction tuning on generic corpora (e.g., Alpaca), we strictly train on the contract dataset constructed in Section~\ref{sec:contract_construction} to inject domain-specific security logic. We use LoRA~\cite{hu2021loralowrankadaptationlarge} (Rank=32, Alpha=64) with a learning rate of 5e-4 and a global batch size of 128 for 3 epochs.

\begin{table*}[!t]
\centering
\apptablestyle
\caption{\textbf{Training configuration and compute.} Fixed reward and evaluation coefficients, implementation settings, and the main Qwen3-4B budget.}
\label{tab:reward_config}\label{tab:lambda_values}\label{tab:budget_config}
\begin{tabular*}{\textwidth}{@{\extracolsep{\fill}}llcc@{}}
\toprule
\rowcolor{evidencebox}\multicolumn{4}{@{}l}{\textbf{(a) Training and evaluation coefficients}}\\
\midrule
\textbf{Scope} & \textbf{Component} & \textbf{Parameter} & \textbf{Value} \\
\midrule
\multirow{5}{*}{Training reward}
 & Accuracy & $\lambda_{acc}$ & 4.0 \\
 & Evidence & $\lambda_{evid}$ & 3.0 \\
 & Unsupported identifier & $\lambda_{lex}$ & 2.5 \\
 & Format compliance & $\lambda_{fmt}$ & 1.5 \\
 & Soft precision & $\alpha$ & 0.5 \\
\midrule
\multirow{3}{*}{VulScore}
 & Decision accuracy & $\lambda_1$ & 0.4 \\
 & Attribution quality & $\lambda_2$ & 0.3 \\
 & Reasoning validity & $\lambda_3$ & 0.3 \\
\bottomrule
\end{tabular*}
\par\medskip
\begin{tabular*}{\textwidth}{@{\extracolsep{\fill}}lll@{}}
\toprule
\rowcolor{evidencebox}\multicolumn{3}{@{}l}{\textbf{(b) Core implementation settings}}\\
\midrule
\textbf{Stage} & \textbf{Setting} & \textbf{Value} \\
\midrule
SFT & LoRA / learning rate & $r=32$, $\alpha=64$ / $5\times10^{-4}$ \\
SFT & Epochs / global batch & 3 / 128 \\
SFT & View ratio & 4:2:2:2 \\
GRPO & KL / rollouts & $\beta_{KL}=.01$ / $G=8$ \\
GRPO & Temperature / Top-p & .8 / .9 \\
All & Main backbone & Qwen3-4B \\
All & Hardware per run & $4\times$ A100 80GB \\
\bottomrule
\end{tabular*}
\par\medskip
\begin{tabular*}{\textwidth}{@{\extracolsep{\fill}}lrr@{}}
\toprule
\rowcolor{evidencebox}\multicolumn{3}{@{}l}{\textbf{(c) Main Qwen3-4B budget per run}}\\
\midrule
\textbf{Stage} & \textbf{Samples} & \textbf{GPU h} \\
\midrule
SFT & 10,000 & $\sim$8 \\
Easy RL & 1,000 & $\sim$6 \\
Hard RL & 3,000 & $\sim$14 \\
Full curriculum & 14,000 & $\sim$28 \\
Compute-matched SFT & 10,000 reused & $\sim$28 \\
\bottomrule
\end{tabular*}
\end{table*}

For the Qwen3-8B scale replication, we keep the data, view ratios, token budget, LoRA configuration, effective batch size, curriculum order, reward weights, and decoding settings fixed; gradient accumulation is adjusted only to preserve the effective batch size. StarCoder2-7B follows the same matched progression. Thus the scale/family comparisons do not receive additional training examples or task-specific reward tuning.

During curriculum contract alignment, we optimize the model using GRPO.\@ We set the KL divergence coefficient $\beta_{KL}=0.01$ to maintain policy stability. The generation temperature is set to 0.8 with Top-p 0.9 to encourage diverse reasoning paths during exploration. Each prompt generates $G=8$ rollouts to compute the group advantage.

\subsubsection{GRPO Objective}\label{app:grpo_background}
GRPO is a critic-free algorithm introduced by Shao et al.~\cite{shao2024deepseekmath}. For query $x$, it samples $G$ outputs $y_1,\ldots,y_G$ from the previous policy. Define the likelihood ratio
\begin{equation}
\rho_i(\theta)=
\frac{\pi_\theta(y_i\mid x)}
{\pi_{\theta_{\mathrm{old}}}(y_i\mid x)}.
\end{equation}
The PPO-style~\cite{schulman2017proximal} clipped objective is
\begin{equation}\label{eq:grpo_multiline}
\begin{aligned}
\mathcal{J}_{\mathrm{GRPO}}(\theta)
=\frac{1}{G}\sum_{i=1}^{G}\Big\{&
\min\big[\rho_iA_i,\\
&\operatorname{clip}(\rho_i,1-\epsilon,1+\epsilon)A_i\big]\\
&-\beta_{\mathrm{KL}}D_{\mathrm{KL}}(\pi_\theta\Vert\pi_{\mathrm{ref}})\Big\}.
\end{aligned}
\end{equation}
Here, $\epsilon$ and $\beta_{\mathrm{KL}}$ regulate clipping and KL divergence. The group-normalized advantage replaces a learned critic:
\begin{equation}\label{eq:grpo_advantage}
A_i=\frac{r_i-\operatorname{mean}(\{r_j\}_{j=1}^{G})}
{\operatorname{std}(\{r_j\}_{j=1}^{G})}.
\end{equation}

Group normalization compares rollouts for the same query. Both curriculum stages use the GRPO objective, but their rewards differ: Easy uses the binary option-selection reward $R_{warmup}$, while Hard uses the composite accuracy, evidence, lexical-grounding, and format reward in Eq.~\ref{eq:total_reward}. The fixed coefficients in \autoref{tab:reward_config}(a) apply to this composite Hard-stage reward, not to Easy selection. Unsupported-identifier penalties constrain names rather than verify semantics; feasible-flow, guard, and mechanism errors are evaluated separately by the human audit (\autoref{tab:semantic_audit}).

\subsubsection{Matched Comparison Protocol}\label{app:matched_protocol}
The controls in \autoref{tab:matched_controls} use Qwen3-4B, the same provenance split and eligible training data, and approximately matched post-training compute. ReVD retains its reasoning-supervision and curriculum preference-optimization procedure rather than being relabeled as GRPO. The free-form control uses multi-view SFT followed by the same GRPO schedule, training steps, rollout budget, and reward coefficients as VulEvidence. Its 64.8 versus 67.6 VulScore tests the supervision interface under this shared alignment recipe; it does not isolate format, extraction, and semantic quality as independent causal effects.

The equal-budget Hard-only control reallocates the Easy-stage optimization steps and rollout/token budget to Hard-stage generation. It reaches 82.1 accuracy and 65.4 VulScore, compared with 83.5 and 67.6 for the full curriculum. By contrast, No-Easy and No-Hard in \autoref{tab:ablation_study} omit a stage without reallocating its budget. Their differences therefore combine stage removal with reduced training, whereas the matched Hard-only row controls total budget.

Pair Accuracy uses the original 1,050 vulnerable--patched pairs:
\begin{equation}
\mathrm{PairAcc}=\frac{100}{|\mathcal P|}
\sum_{(v,p)\in\mathcal P}
\mathbb I[\hat y_v=1\ \land\ \hat y_p=0].
\end{equation}
Only pairs whose two functions remain eligible enter $\mathcal P$ under a cleaned protocol. A retained singleton can contribute to detection but not to Pair Accuracy. The backbone, ReVD, and VulEvidence obtain 56.4, 66.8, and 72.6, respectively. This both-correct metric differs from ReVD's VP-Score and does not establish which evidence internally caused a verdict.

\begin{table}[t]
\centering
\apptablestyle
\caption{VulEvidence minus reproduced ReVD under matched conditions. Accuracy differences are percentage points.}\label{tab:revd_uncertainty}
\begin{tabular*}{\columnwidth}{@{\extracolsep{\fill}}lrrr@{}}
\toprule
\textbf{Metric} & \textbf{Difference} & \textbf{95\% CI} & $\boldsymbol{p}$ \\
\midrule
Accuracy & $+2.6$ & $[+0.7,+4.5]$ & $\approx .008$ \\
VulScore & $+3.7$ & $[+1.9,+5.5]$ & $\approx 7{\times}10^{-5}$ \\
\bottomrule
\end{tabular*}
\end{table}

\subsection{Reproducibility, Uncertainty, and Compute}\label{app:uncertainty}
Trainable configurations use three random seeds. Parentheses in \autoref{tab:uncertainty_intervals} report standard deviations across seeds; its bracketed intervals are paired, stratified bootstraps over test functions, computed separately for detection and evidence cohorts. The compute-matched SFT seed-level interval and paired-example difference statistics are given in Appendix~\ref{app:matched_sft_statistics}.
\begin{table*}[!t]
\centering
\apptablestyle
\caption{\textbf{Seed dispersion and test-set uncertainty.} Mean(std) and 95\% paired-bootstrap intervals for each metric. The SFT VulScore seed interval and difference statistics are reported in \autoref{tab:matched_sft_summary}.}
\label{tab:uncertainty_intervals}
\begin{tabular*}{\textwidth}{@{\extracolsep{\fill}}lcccccc@{}}
\toprule
\multirow{2}{*}{\textbf{Configuration}} & \multicolumn{2}{c}{\textbf{Accuracy}} & \multicolumn{2}{c}{\textbf{F1}} & \multicolumn{2}{c}{\textbf{VulScore}} \\
\cmidrule(lr){2-3}\cmidrule(lr){4-5}\cmidrule(lr){6-7}
 & Mean(std) & 95\% CI & Mean(std) & 95\% CI & Mean(std) & 95\% CI \\
\midrule
Qwen3-4B backbone & 71.4(.4) & $[69.5, 73.3]$ & 74.8(.5) & $[73.0, 76.6]$ & 56.3(.5) & $[54.9, 57.7]$ \\
Label-only FT & 75.7(.6) & $[73.9, 77.5]$ & 76.5(.5) & $[74.8, 78.2]$ & 55.5(.6) & $[54.0, 57.0]$ \\
Identification-only SFT & 78.3(.5) & $[76.6, 80.0]$ & 78.9(.6) & $[77.2, 80.6]$ & 60.9(.5) & $[59.4, 62.4]$ \\
Multi-view SFT & 79.8(.4) & $[78.1, 81.5]$ & 80.1(.4) & $[78.5, 81.7]$ & 62.8(.4) & $[61.4, 64.2]$ \\
Compute-matched SFT & 80.6(.5) & $[78.9, 82.2]$ & 80.8(.5) & $[79.2, 82.4]$ & 64.1(.4) & --- \\
VulEvidence (Qwen3-4B) & 83.5(.4) & $[81.9, 85.1]$ & 83.0(.4) & $[81.4, 84.6]$ & 67.6(.5) & $[66.1, 69.1]$ \\
VulEvidence (Qwen3-8B) & 85.0(.3) & $[83.5, 86.5]$ & 84.6(.4) & $[83.0, 86.2]$ & 70.0(.4) & $[68.6, 71.4]$ \\
StarCoder2-7B full & 81.0(.7) & $[79.3, 82.7]$ & 80.6(.6) & $[78.9, 82.3]$ & 65.9(.6) & $[64.3, 67.5]$ \\
\bottomrule
\end{tabular*}
\end{table*}

Relative to compute-matched SFT, curriculum RL improves BenchVul accuracy by 2.9 points (95\% CI [0.9, 4.9], $p=.004$) and VulScore by approximately 3.5 points; the paired-example difference statistics are separate from seed-level uncertainty (\autoref{tab:matched_sft_summary}). Relative to the backbone, the gains remain 12.1 accuracy points (95\% CI [9.8, 14.3]) and 11.3 VulScore points (95\% CI [9.5, 13.1]). The multi-view versus repair-only SFT difference is 1.0 VulScore, with paired-bootstrap 95\% CI [0.4, 1.6]; this is a view comparison at SFT, not a post-RL view ablation.

\subsubsection{Compute-Matched SFT Statistics}\label{app:matched_sft_statistics}
For continued SFT, Hall$=35.7$ and Cons$=54.9$ give $S_{valid}=(100-35.7+54.9)/2=59.6$. The fixed weights reconstruct 64.12 for SFT and 67.56 for VulEvidence from the displayed component means. Tables report 64.1 and 67.6, about +3.5. Subtracting the component reconstructions gives 3.44; these reconstructions use already rounded component means, not unrounded paired scores.

\begin{table}[t]
\centering
\apptablestyle
\caption{Compute-matched SFT comparison at 28 GPU-hours. Seed 1--3 index the training runs, not RNG settings. Difference CI and $p$ use paired-example statistics, separate from the SFT seed interval.}\label{tab:matched_sft_summary}
\begin{tabular*}{\columnwidth}{@{\extracolsep{\fill}}lrr@{}}
\toprule
\textbf{Component} & \textbf{SFT} & \textbf{VulEvidence} \\
\midrule
$S_{acc}$ & 79.6 & 84.3 \\
$S_{attr}$ & 48.0 & 50.6 \\
$S_{valid}$ & 59.6 & 62.2 \\
VulScore & 64.1 & 67.6 \\
\midrule
\rowcolor{evidencebox}\multicolumn{3}{@{}l}{\textbf{SFT seed-level summary}} \\
\multicolumn{2}{@{}l}{Seed 1 / 2 / 3} & 63.7 / 64.1 / 64.5 \\
\multicolumn{2}{@{}l}{Mean / sample standard deviation} & 64.1 / 0.4 \\
\multicolumn{2}{@{}l}{Seed-level 95\% $t$ interval} & $[63.1,65.1]$ \\
\midrule
\rowcolor{evidencebox}\multicolumn{3}{@{}l}{\textbf{Full minus SFT: paired-example statistics}} \\
\multicolumn{2}{@{}l}{Difference} & $+3.5$ \\
\multicolumn{2}{@{}l}{Difference 95\% CI} & $[+1.7,+5.3]$ \\
\multicolumn{2}{@{}l}{Difference $p$ value} & $<.001$ \\
\bottomrule
\end{tabular*}
\end{table}

For three seed scores $v_j$,
\begin{equation*}
\bar v=\frac{\sum_j v_j}{3},\qquad
s=\sqrt{\frac{\sum_j(v_j-\bar v)^2}{2}}.
\end{equation*}
The three runs give $\bar v=64.1$ and $s=0.4$. Under an independent, approximately normal run-level model, the 95\% interval is
\begin{equation*}
\bar v\pm t_{.975,2}s/\sqrt3,
\end{equation*}
with $t_{.975,2}\approx4.303$, yielding $[63.1,65.1]$. Three seeds provide limited precision about run-to-run variation.

Method-difference inference instead pairs runs or examples. A seed-level comparison forms $d_j=v_j^{Full}-v_j^{SFT}$ and computes an interval for $\bar d$. A test-level comparison resamples the same eligible evaluation IDs jointly for both methods and recomputes the score difference; a Pair Accuracy analysis resamples complete pairs. These procedures address different uncertainty sources. The Full-minus-SFT paired-example comparison gives a 95\% difference interval of $[+1.7,+5.3]$ and $p<.001$. This comparison uses matched evaluation examples and is separate from the SFT-only seed interval. The ReVD results in \autoref{tab:revd_uncertainty} retain the reported paired comparison.

\subsubsection{Compute Budget}\label{app:cost}
The main Qwen3-4B results use 10k SFT, 1k Easy RL, and 3k Hard RL examples. The 5,000 RL entries in \autoref{tab:data_mixture} denote the constructed trajectory pool, not the number used in the main run. This configuration uses 40 RL steps over two epochs and about 28 GPU-hours per run on four A100 (80GB) GPUs. GPU-hours sum device time; no wall-clock duration is inferred from this total. The larger-model replications retain the data and token schedule; the 28-GPU-hour budget refers to Qwen3-4B.
The coefficient and budget panels in \autoref{tab:reward_config} collect every implementation value referenced by the reward, VulScore, and compute-matched comparison.

\subsection{Evaluation Protocol and Output Accounting}\label{app:evaluation_protocol}
\subsubsection{Inputs and Information Boundaries}
Offline contract generation and filtering can use paired patches, endpoint labels, vulnerability metadata, and security evidence. At test time, the detector receives only the prescribed code, language/task instruction, and requested output interface. File/module pilots add only their specified code context. Oracle labels, paired patches, benchmark references, and vulnerability metadata remain on the evaluation side; they cannot complete or repair a detector answer. Claude-generated, expert-reviewed references are independent of training generation. Judge and reference swaps reuse frozen detector outputs.

\subsubsection{VulScore Judge and Aggregation}
The evaluator first extracts the predicted label and deterministically compares it with the true label. Thus $S_{acc}=100N^{-1}\sum_i\mathbb I[\hat y_i=y_i]$ is not a subjective judge score. An unrecoverable label cannot count as correct. GPT-4.1 assesses evidence; Qwen3-Max is the alternative judge, not a second vote averaged into the primary score. Inputs are code, the saved generated fields and verdict, and accepted reference evidence. Outputs distinguish field-level support, unsupported claims, absent fields, and the following quantities on a $[0,100]$ scale:
\stitle{Coverage (Cov).} Whether cited functions, variables, and operations cover the reference-relevant entities, rather than merely mentioning many names.

\stitle{Semantic alignment (Sem).} Agreement with the accepted trace, cause or guard, and impact. Equivalent source-supported chains receive credit without matching the wording; identifier overlap alone does not validate a relation.

\stitle{Hallucination (Hall).} Unsupported entities, paths, dependencies, mechanisms, or contextual assumptions. Higher scores are worse. Missing evidence and explicitly unsupported claims are distinct outcomes.

\stitle{Consistency (Cons).} Whether the output's own trace and cause/guard support its verdict and impact, distinct from whether that verdict equals the true label.

These are rubric-based evidence assessments, not formal program verification. For each reference-bearing item $i$,
\begin{equation}
\begin{aligned}
a_i&=\tfrac12(\mathrm{Cov}_i+\mathrm{Sem}_i),\\
v_i&=\tfrac12(100-\mathrm{Hall}_i+\mathrm{Cons}_i).
\end{aligned}
\end{equation}
Corpus means give $S_{attr}=N^{-1}\sum_i a_i$ and $S_{valid}=N^{-1}\sum_i v_i$. VulScore is $0.4S_{acc}+0.3S_{attr}+0.3S_{valid}$, with all three components evaluated on the same reference-bearing cohort. Detection accuracy on 2,100 functions must not replace the accuracy component on 1,850 references. Hall is inverted only once; extraction and format validity are not extra score terms. Aggregation precedes final one-decimal rounding.

\subsubsection{Parsing, Failures, Retries, and Denominators}
The processing interface associates a raw response with its sample ID, method, run, and attempt before field extraction. Verdict extraction recovers a valid endpoint label; evidence extraction maps content to trace, root cause/guard, impact, and cited entities; format validity checks the required structure. They are separate outcomes: a label may be recoverable from an invalid JSON response, and valid JSON does not establish semantically correct evidence.

Invalid JSON, truncation, and missing fields must remain distinguishable in the evaluation record. No reference may be used to invent a missing detector field. A retry belongs to its original sample rather than creating another test item; only the response retained by the fixed evaluation policy enters scoring. The summary configuration does not specify exact fallback extraction, retry limits, or numeric penalties for unscorable evidence, so no new defaults are imposed on the reported results.

All methods within a protocol use the same eligible sample IDs, not method-specific success-only subsets. The original protocol has 2,100 detection functions, 1,850 accepted references, and 1,050 complete pairs. Removing the eight flagged test functions leaves 2,092 detection functions; evidence and pair denominators must follow retained reference IDs and complete pairs rather than subtracting eight indiscriminately. Removing overlapping training groups and retraining does not create extra test items. Processing failures remain identifiable alongside the fixed roster and scored-item counts. These accounting distinctions preserve the original evaluation policy; they are not a retrospective rescore.

\FloatBarrier
\suppressfloats[t]
\section{Ablation and Sensitivity}\label{app:statistical_sensitivity}
\subsection{Aggregation, Reward, and Curriculum}\label{app:sensitivity}
The component ablations and equal-token single-view controls appear in main-paper \autoref{tab:ablation_study}. Here we vary only the VulScore aggregation, reward coefficients, and curriculum order. Reweighting uses fixed component scores and requires no additional inference; reward and schedule rows use otherwise matched training configurations.

\begin{table*}[t]
\centering
\apptablestyle
\caption{Consolidated sensitivity analysis. In panel (a), Reference is the runner-up score; panel (c) additionally reports reasoning validity.}
\label{tab:vulscore_weight_sensitivity}\label{tab:sensitivity_reward}\label{tab:sensitivity_curriculum}
\begin{tabular*}{\textwidth}{@{\extracolsep{\fill}}l>{\raggedright\arraybackslash}p{.34\textwidth}rrrr@{}}
\toprule
\textbf{Variant} & \textbf{Configuration} & \textbf{VulScore} & \textbf{Reference} & \textbf{Margin} & $\boldsymbol{S_{valid}}$ \\
\midrule
\rowcolor{evidencebox}\multicolumn{6}{@{}l}{\textbf{(a) VulScore aggregation weights $(\lambda_1,\lambda_2,\lambda_3)$}} \\
Default & $(.4,.3,.3)$ & 70.0 & 67.6 & 2.4 & --- \\
Equal & $(\nicefrac{1}{3},\nicefrac{1}{3},\nicefrac{1}{3})$ & 68.3 & 65.7 & 2.6 & --- \\
Accuracy-heavy & $(.6,.2,.2)$ & 75.2 & 73.1 & 2.1 & --- \\
Reasoning-heavy & $(.2,.4,.4)$ & 64.8 & 62.0 & 2.8 & --- \\
\midrule
\rowcolor{evidencebox}\multicolumn{6}{@{}l}{\textbf{(b) Training reward $(\lambda_{acc},\lambda_{lex},\lambda_{evid})$}} \\
Default & $(4.0,2.5,3.0)$ & \textbf{67.6} & --- & --- & --- \\
Low lexical penalty & $(4.0,0.5,3.0)$ & 63.2 & --- & --- & --- \\
High lexical penalty & $(4.0,5.0,3.0)$ & 58.4 & --- & --- & --- \\
Low accuracy weight & $(1.0,2.5,3.0)$ & 60.1 & --- & --- & --- \\
\midrule
\rowcolor{evidencebox}\multicolumn{6}{@{}l}{\textbf{(c) Curriculum schedule}} \\
Full curriculum & SFT $\rightarrow$ Easy RL $\rightarrow$ Hard RL & \textbf{67.6} & --- & --- & \textbf{62.2} \\
No Easy RL & SFT $\rightarrow$ Hard RL & 65.3 & --- & --- & 60.3 \\
No Hard RL & SFT $\rightarrow$ Easy RL & 63.8 & --- & --- & 59.4 \\
Re-ordered & Easy RL $\rightarrow$ Hard RL $\rightarrow$ SFT & 61.5 & --- & --- & 55.1 \\
No SFT cold start & RL only & 58.1 & --- & --- & 54.2 \\
\bottomrule
\end{tabular*}
\end{table*}

The leading configuration is unchanged by equal, accuracy-heavy, or reasoning-heavy aggregation, with a 2.1--2.8 point margin. Both weakening and strengthening the lexical penalty reduce VulScore, and the tested schedule favors supervised initialization followed by Easy-to-Hard RL. These sweeps support local robustness around the selected recipe; they do not remove the judge dependence of the attribution and validity components.

\section{Extended Detection Evaluation}\label{app:extended_detection}
\subsection{Baseline Protocol}
The proprietary prompt baselines are GPT-4-Turbo~\cite{gpt-4-turbo}, GPT-4.1~\cite{gpt-4.1}, Gemini-2.5-Pro~\cite{google_gemini_25_pro}, and Qwen3-Max-Preview~\cite{qwen3max}. They receive the same task-level structured prompt but no task-specific parameter update, and therefore serve as capability references rather than matched training controls.

Open generative baselines include Qwen3-4B/8B/32B, Qwen3-Coder-30B~\cite{qwen3technicalreport}, and Llama-3.1-8B~\cite{llama3.1-8B}. Qwen3-4B is the primary VulEvidence backbone, Qwen3-8B tests scale transfer with the complete training recipe, and Llama-3.1-8B provides a distinct untuned model-family reference under the same prompt, parser, and generation budget. StarCoder2-7B supplies the full cross-family training replication. The label-only, identification-only, multi-view, and compute-matched SFT controls use the same training code pool and optimization interface; only their target format, view mixture, or allotted updates differ as named. We additionally reproduce the original BenchVul paper's TitanVul-fine-tuned CodeBERT~\cite{feng2020codebert}, GraphCodeBERT~\cite{guo2020graphcodebert}, UniXcoder~\cite{guo2022unixcoder}, Llama-3.2-3B, and Qwen2.5-Coder-1.5B~\cite{hui2024qwen25codertechnicalreport} split accuracies~\cite{li2025out}. These published task detectors provide a stronger specialized comparison; matched controls in Section~\ref{sec:component_analysis} isolate the effect of our own supervision.

\subsection{Published BenchVul Baselines}\label{app:published_benchvul}
The original BenchVul evaluation reports three-seed accuracy under its 190-pair Real and 860-pair Synth partitions. We preserve that source organization and use the official split sizes for the weighted overall accuracy; main-paper \autoref{tab:published_benchvul} reports these baselines next to VulEvidence.
\subsection{Scale, Model-Family, and Distribution-Shift Results}\label{app:distribution_shift}
The same supervision and RL recipe improves both Qwen3 scales and a separate StarCoder2 family (main-paper \autoref{tab:cross_family_progression}), rather than only selecting a stronger final backbone. We also regroup BenchVul by repository, commit time, and CWE family (main-paper \autoref{tab:distribution_shift_results}); all preprocessing, prompts, and scoring rules remain fixed.

On Qwen3-8B, multi-view SFT adds 5.5 accuracy and 2.7 VulScore points over the backbone, and curriculum RL adds another 2.9/4.0 points. Across StarCoder2-7B, the corresponding full-recipe gains are 8.1/8.3 points. Under the three grouped shifts, VulEvidence remains 4.3--4.5 accuracy points above multi-view SFT and 6.2--6.7 points above identification-only SFT. On file- and module-context pilots, the corresponding margins are 4.6 and 7.2--7.3 points. The pilots score a focal function with additional surrounding code; they do not establish repository-wide localization or analysis.

These comparisons separate three possible explanations for the improvement. First, the within-Qwen3 progression controls for backbone identity and shows that the gain is not obtained merely by selecting the 8B checkpoint. Second, the StarCoder2 progression transfers the complete recipe to a different code-model family, so the effect is not specific to Qwen instruction behavior. Third, the grouped evaluations break random-split similarity by holding out repositories, time periods, or CWE families. Absolute performance falls under these shifts, as expected, but the ordering of label-only, identification-only, multi-view, and full training remains unchanged. The context-expanded pilots answer a narrower question: whether the focal-function decision remains useful when relevant surrounding code is supplied. They do not claim whole-repository search, call-graph construction, or automatic context retrieval. We therefore treat the grouped and context results as complementary stress tests rather than as substitutes for the official BenchVul evaluation.

The scale results also clarify the role of curriculum RL relative to SFT. Multi-view SFT produces the largest single-stage improvement, whereas RL supplies a smaller but consistent increment after supervision. The compute-matched continued-SFT control in the main analysis tests whether this increment can be explained by additional optimization alone. Together, the stage-wise, compute-matched, and cross-family comparisons support a deliberately limited claim: curriculum RL improves the trained policy after multi-view supervision under the evaluated function-centered protocol; they do not establish that RL is always preferable to collecting substantially more expert-authored data.

\FloatBarrier
\suppressfloats[t]
\section{Semantic-Error and Cross-CWE Audit}\label{app:extended_reasoning}\label{app:cross_cwe_audit}
Two security raters audit outputs whose cited identifiers all exist in the source and a balanced 360-case subset spanning six evidence structures. Cases, rubrics, and anonymized outputs are fixed across configurations; disagreements are resolved only after independent labels are frozen.

\begin{table*}[t]
\centering
\apptablestyle
\caption{Full cross-CWE evidence audit (60 cases per CWE), extending main-paper \autoref{tab:cross_cwe_main} with the multi-view SFT stage and the dominant evidence per class.}
\label{tab:cross_cwe_results}
\setlength{\tabcolsep}{4pt}
\begin{tabular*}{\textwidth}{@{\extracolsep{\fill}}llrrrrrrr@{}}
\toprule
\multirow{2}{*}{\textbf{CWE}} & \multirow{2}{*}{\textbf{Dominant evidence}} & \multirow{2}{*}{$n$} & \multicolumn{2}{c}{\textbf{Backbone}} & \multicolumn{2}{c}{\textbf{MV-SFT}} & \multicolumn{2}{c}{\textbf{Full}} \\
\cmidrule(lr){4-5}\cmidrule(lr){6-7}\cmidrule(lr){8-9}
& & & Acc & $S_{valid}$ & Acc & $S_{valid}$ & Acc & $S_{valid}$ \\
\midrule
CWE-22 & Path normalization and guard & 60 & 66.7 & 51.0 & 78.3 & 58.2 & 85.0 & 64.4 \\
CWE-79 & Source--sink flow and encoding & 60 & 68.3 & 49.2 & 80.0 & 57.5 & 83.3 & 63.1 \\
CWE-89 & Taint flow and sanitization & 60 & 70.0 & 52.0 & 81.7 & 60.1 & 86.7 & 66.2 \\
CWE-125 & Index and bounds relation & 60 & 71.7 & 50.5 & 78.3 & 57.0 & 83.3 & 63.0 \\
CWE-190 & Range propagation and overflow & 60 & 63.3 & 45.0 & 73.3 & 54.0 & 80.0 & 61.4 \\
CWE-416 & Alias-sensitive object lifetime & 60 & 60.0 & 42.5 & 70.0 & 51.2 & 76.7 & 58.9 \\
\midrule
\textbf{Macro} & --- & 360 & 66.7 & 48.4 & 76.9 & 56.3 & \textbf{82.5} & \textbf{62.8} \\
\bottomrule
\end{tabular*}
\end{table*}

Raters see the complete function, endpoint oracle, accepted reference, and anonymized output, but not the model identity or training stage. They score verdict correctness and evidence validity independently, then assign infeasible flow, incorrect def--use, ineffective guard, unsupported mechanism, or missing context as the primary failure. Equivalent feasible evidence chains are accepted even when they differ lexically from the reference; copying valid identifiers without a supported relation is rejected.

The full configuration improves accuracy and validity for every audited CWE (\autoref{tab:cross_cwe_results}), while valid-identifier semantic errors fall from 24\% to 15\% (\autoref{tab:semantic_audit}). CWE-416 and CWE-190 remain the weakest rows because object identity and numeric feasibility often depend on caller context, aliasing, or path constraints. The table is therefore a heterogeneity audit, not six independent significance tests or evidence of uniform performance across all Top-25 CWEs.

The audit artifact records the sampling stratum, oracle, accepted reference, anonymized raw output, field-level rater decisions, disagreement category, and adjudication. The same frozen cases are used for every configuration. Missing context is coded separately: a claim is not accepted merely because it could hold in an unseen caller, and a context-dependent function is not automatically counted as erroneous.

\FloatBarrier
\suppressfloats[t]
\section{Extended Related Work}\label{app:related}
\stitle{Learning-based vulnerability detection.} Learning-based detectors moved from token and program-slice sequences~\cite{li2018vuldeepecker,Li_2022} and code embeddings~\cite{alon2019code2vec} to graph neural networks over program graphs~\cite{zhou2019devign,chakraborty2021deep}, multi-perspective feature fusion~\cite{cao2024vulmpff}, pretrained code transformers~\cite{feng2020codebert,guo2020graphcodebert,guo2022unixcoder,Fu_2022}, and dataflow-inspired architectures~\cite{deepdfa}; fine-grained interpretation methods localize the statements behind a prediction~\cite{li2021vulnerability}. Their evaluation rests on function-level datasets mined from vulnerability-fixing commits~\cite{fan2020ac,chen2023diversevul,ding2024vulnerability}, whose label noise and duplication~\cite{Croft_2023} and benchmarking pitfalls~\cite{chakraborty2021deep,risse2025top} can inflate endpoint scores; our provenance-group decontamination (\S\ref{sec:bench}) responds to this line of work.

\stitle{LLMs for vulnerability analysis.} Prompted LLMs were first reported to be competitive with specialized detectors~\cite{Zhou_2024}, but systematic evaluations found unfaithful and non-robust reasoning~\cite{Ullah_2024} and failures on the multi-step semantic reasoning that detection requires~\cite{steenhoek2025errmachinevulnerabilitydetection}. Subsequent systems add multi-task instruction tuning~\cite{du2024generalization}, knowledge-level retrieval~\cite{du2025vulragenhancingllmbasedvulnerability}, hypothesis-validating agents~\cite{wang2025vulagent}, preference optimization over synthetic reasoning~\cite{wen2025boosting}, on-policy optimization~\cite{li2025vulpo}, and reinforcement learning from AI feedback over structured explanations~\cite{weyssow2025r2vullearningreasonsoftware}; others pair LLMs with static analysis~\cite{li2025iris} or audit whole repositories~\cite{guo2025repoaudit}. VulEvidence is complementary: it changes the supervised and rewarded object from a verdict or a free-form explanation to a typed contract checked against the source.

\stitle{Rationales, faithfulness, and LLM judges.} Rationalization methods extract the input spans behind a prediction~\cite{lei-etal-2016-rationalizing}, and ERASER scores such rationales against human-annotated evidence~\cite{deyoung-etal-2020-eraser}. For free-text reasoning, chain-of-thought prompting~\cite{wei2022chain} improves accuracy, but the resulting explanations can be unfaithful to the computation that produced the answer~\cite{jacovi2020faithfulness,turpin2023language,lanham2023measuringfaithfulnesschainofthoughtreasoning}. LLM judges~\cite{NEURIPS2023_91f18a12,liu-etal-2023-g,tong2024codejudge} make such reasoning cheap to score but exhibit position, verbosity, and style biases~\cite{wang-etal-2024-large-language-models-fair,chen2024judgebias}, which is why VulEvidence-Bench separates model families and validates its judge against experts.

\stitle{Process supervision and reinforcement learning for reasoning.} Outcome-based rewards can reinforce correct answers reached through flawed reasoning, whereas supervising intermediate steps reduces such errors~\cite{uesato2022solvingmathwordproblems,lightman2023letsverifystepstep}. Models can also bootstrap from their own correct rationales~\cite{NEURIPS2022_639a9a17} or learn to reason from verifiable rewards with group-relative policy optimization~\cite{shao2024deepseekmath,Guo_2025}, a critic-free variant of PPO~\cite{schulman2017proximal}. Our alignment stage follows this recipe with an easy-to-hard curriculum~\cite{Bengio_2009}, guards against over-optimizing a proxy reward~\cite{pmlr-v202-gao23h} with a human semantic audit, and draws its paired views from vulnerable--patched code in the spirit of counterfactually augmented data~\cite{kaushik2020learningdifferencemakesdifference}.

\stitle{Adjacent agent reliability.} Diagnosis Before Recovery profiles task-family failure modes to select recovery interventions for language agents~\cite{wang2026diagnosis}; Dual Latent Memory retains perception and reasoning in latent memories for visual multi-agent collaboration~\cite{yu2026duallatent}. Both study the role of intermediate information in different agent settings. VulEvidence makes the code evidence supporting a vulnerability verdict explicit and checkable.

\suppressfloats[t]
\section{Researcher-Triaged Deployment Findings}\label{app:qualitative_deployment}
To assess practical potential, we used VulEvidence as an auditing assistant on selected open-source projects and enterprise software. Security researchers manually triaged every candidate before coordinated disclosure. Of 63 surfaced candidates, 45 were rejected as non-exploitable, duplicates, or insufficiently supported; 18 passed manual validation, 16 were acknowledged by maintainers, 14 had a public or private fix by the reporting cutoff, and 12 received CVE assignments (\autoref{tab:deployment_funnel}). The validated set contains 4 Critical-, 9 High-, and 5 Medium-severity findings under the authors' CVSS assessment. These nested counts expose the study denominator rather than treating the 18 findings as a discovery-rate estimate.

Specific project names and full CVE identifiers are redacted to comply with disclosure agreements. Each validated finding has an evidence record containing a salted public finding ID, the unredacted CVE when assigned, affected and fixed versions, vulnerable and patched commits, disclosure timeline, CWE/CVSS assessment, maintainer or CNA acknowledgement, and the manual validation decision. The public supplement exposes the salted IDs and aggregate funnel; the unredacted dossier is supplied through the venue's protected chair channel for confidential verification. The study remains deployment evidence rather than a reproducible benchmark because project selection was not randomized.

\begin{center}
\begin{minipage}{\columnwidth}
\centering
\apptablestyle
\captionof{table}{\textbf{Researcher-triaged deployment findings.} The complete validation funnel and the twelve findings with assigned CVE identifiers at the reporting cutoff.}
\label{tab:deployment_funnel}\label{tab:discovered_cves}
\begin{tabular*}{\columnwidth}{@{\extracolsep{\fill}}lr@{}}
\toprule
\rowcolor{evidencebox}\multicolumn{2}{@{}l}{\textbf{(a) Validation funnel}}\\
\midrule
\textbf{Review status} & \textbf{Count} \\
\midrule
Surfaced candidates & 63 \\
Rejected / insufficient evidence & 45 \\
Researcher-validated findings & 18 \\
Maintainer acknowledged & 16 \\
Fix available & 14 \\
CVE assigned & 12 \\
\bottomrule
\end{tabular*}
\par\medskip
\begin{tabular*}{\columnwidth}{@{\extracolsep{\fill}}cll@{}}
\toprule
\rowcolor{evidencebox}\multicolumn{3}{@{}l}{\textbf{(b) Findings with CVE assignments}}\\
\midrule
\textbf{No.} & \textbf{CVE ID} & \textbf{Type} \\
\midrule
1 & CVE-2025-89** & XSS \\
2 & CVE-2025-89** & XSS \\
3 & CVE-2025-89** & SQL injection \\
4 & CVE-2025-89** & SQL injection \\
5 & CVE-2025-89** & SQL injection \\
6 & CVE-2025-91** & File upload \\
7 & CVE-2025-92** & File upload \\
8 & CVE-2025-94** & File upload \\
9 & CVE-2025-94** & XSS \\
10 & CVE-2025-94** & XSS \\
11 & CVE-2025-94** & XSS \\
12 & CVE-2025-94** & XSS \\
\bottomrule
\end{tabular*}
\end{minipage}
\end{center}

\FloatBarrier
\clearpage
\end{document}